\pdfoutput=1
\documentclass[12pt]{article}

\usepackage[margin=1in]{geometry}
\usepackage{graphicx}%
\usepackage[title]{appendix}%
\usepackage{amsmath, amsthm, amssymb, amsfonts, bbm, setspace, bigints}%
\usepackage{booktabs}
\usepackage[super,sort&compress,comma]{natbib}
\usepackage[colorlinks=true, linkcolor=blue, citecolor=blue, urlcolor=blue]{hyperref}
\usepackage{microtype}
\usepackage{setspace}
\usepackage{xcolor}
\usepackage{placeins}

\newcommand{\R}{\mathbb{R}}
\newcommand{\bX}{\mathbf{X}}
\newcommand{\bZ}{\mathbf{Z}}
\newcommand{\by}{\mathbf{y}}

\newcommand{\bbeta}{\boldsymbol{\beta}}

\newcommand{\bOmega}{\boldsymbol{\Omega}}

\newcommand{\bD}{\mathbf{D}}
\newcommand{\PG}{\mathrm{PG}}

\newcommand{\calM}{\mathcal{M}}

\DeclareMathOperator*{\argmax}{arg\,max}

\renewcommand{\citenum}[1]{\citealp{#1}}
\title{Measuring molecular recoverability in pathology foundation models}
\author{Sagnik Bhadury$^{1}$, Reva Kulkarni$^{2}$, Arvind Rao$^{2}$\\[4pt]
\small $^{1}$University of Pennsylvania, Philadelphia, PA, USA\\
\small $^{2}$University of Michigan, Ann Arbor, MI, USA}
\date{}

\begin{document}
\maketitle

\begin{abstract}
Benchmarks compare pathology foundation models by the performance of classifiers trained on their embeddings. We introduce PathMI, a sparsity-adaptive, marginal-likelihood-based framework for operational measurement of molecular recoverability in specified pathology representations. We distinguish represented, incremental and usable recoverability, reporting permutation calibration, numerical reproducibility, patient-level uncertainty and patient-held-out evaluation. Across 693 TCGA patients, three molecular states, four models and 192 configurations, measured recoverability varies with the analytical representation, and many model contrasts are small relative to measurement variability. Recoverability Records document the measurement protocol, evidence status and sampling sensitivity; nine of twelve meet the operational resolution criterion. Simulations show that positive pooled recoverability can coexist with absent information in a subgroup. For linear mean-pooled representations, the fitted patient-level logit decomposes exactly into tile-level contributions, enabling visualization of model-associated evidence.
\end{abstract}

Pathology foundation models, vision transformers trained by self-supervision on hundreds of thousands to over a million slides, now supply the representation on which most slide-based analyses are built\cite{chen2024uni, vorontsov2024virchow, xu2024gigapath, lu2024conch}. Each tile of a slide is embedded once into a vector of 768 to 2560 coordinates and the vectors replace the pixels in every downstream task. Public models number in the dozens\cite{li2025survey}, and the two largest benchmarks disagree on their ordering, which changes with the task and the training-set size\cite{neidlinger2025benchmarking, campanella2025clinical}. Such comparisons are also fragile. Tiles of one patient that reach both the training and the validation set inflate reported performance by up to 41 percent\cite{bussola2021ai}, and the sites that submitted TCGA slides leave signatures that deep networks detect and exploit\cite{howard2021impact}. Both benchmarks measure what one classifier achieved. Neither measures how much information about the patient's state the frozen embeddings carry in the first place, which bounds every classifier and is what a laboratory choosing a model would want to know before training any.

The states we study leave a trace in routine histology. Microsatellite instability in colorectal cancer marks a deficient mismatch repair system whose tumours respond to immune checkpoint blockade\cite{le2015pd1, le2017mismatch} and show a morphology that deep networks recover from the slide at clinical grade\cite{kather2019deep, echle2020clinical}. In prostate cancer, rearrangements placing an ETS transcription factor, most often ERG, under the TMPRSS2 promoter occur in about half of tumours\cite{tomlins2005recurrent}; the fusion is not visible to the eye, yet networks that pool tiles by attention\cite{ilse2018attention} detect it from whole slides\cite{dadhania2022leveraging, omar2024semisupervised}, and deep networks predict a wide range of molecular alterations from H\&E across cancers\cite{kather2020pancancer, fu2020pancancer, bilal2021development}. A frozen embedding should therefore carry part of that information, and the questions are how much, for which model, and where in the tissue.

We call the quantity at stake molecular recoverability: the information in a representation about the target state, measured by the mutual information between a patient's embedding and the state, which does not depend on a classifier and is bounded by the entropy of the label\cite{cover2006elements, pimentel2020information}. The question has a counterpart in natural language processing, where probes of frozen representations are read against control tasks that assign random outputs\cite{hewitt2019designing} and through the description length of the labels given the representation\cite{voita2020information}. Estimating it for a few hundred patients and thousands of coordinates is difficult for three reasons. Plug-in estimators need a density in the dimension of the embedding, where they are inconsistent\cite{paninski2003estimation, kraskov2004estimating}. An estimator that fits a model of the state rewards every coordinate it adds, so variable selection must be part of the estimator and must not inflate it; the $\ell_1$ penalty standard in this role\cite{tibshirani1996lasso, friedman2010glmnet} over-selects when the signal is sparse and the coordinates are correlated. And variational estimators\cite{belghazi2018mine, oord2018representation, poole2019variational} are loose at small samples by construction\cite{song2020understanding, mcallester2020formal}, and estimators that look accurate on Gaussian benchmarks can behave differently on sparse and long-tailed distributions\cite{czyz2023beyond}. Finally, a difference-of-entropies estimate is positive under independence in finite samples, and an estimate computed by Markov chain Monte Carlo carries a simulation error that is seldom reported\cite{flegal2008markov}, so a value of a few hundredths of a nat cannot be interpreted without the null it is compared against and the numerical tolerance below which two values cannot be told apart.

Molecular recoverability is a property of the evaluated representation and target, not of the foundation model in isolation. Information may be lost during feature extraction, pooling or projection, while additional information may remain inaccessible to a particular readout or unresolved at the available sample size. Distinguishing these possibilities is important when computational representations are reused as evidence in downstream scientific analyses.

\begin{figure*}
\centering
\includegraphics[width=\textwidth]{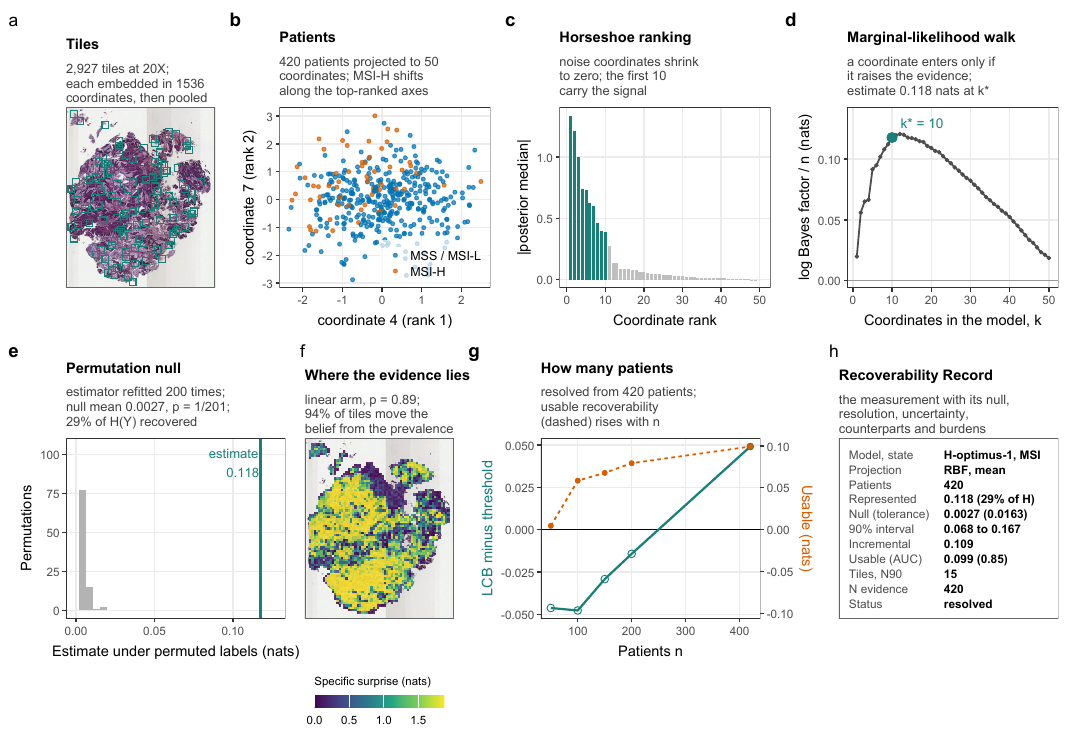}
\caption{\textbf{The measurement, followed through the pipeline for one model and state.}
Every panel is an output of the analysis for H-optimus-1 and microsatellite instability in the colorectal cohort: its Recoverability Record arm (RBF kernel PCA, mean pooling) in b to e, g and h, and the same model's linear arm, whose fitted linear logit decomposes exactly into tile contributions, in f. \textbf{a}, An MSI-high slide with its tissue tiles at 20X (one tile in 25 outlined); every tile is embedded once by the frozen model, and the tiles of a patient's slides are pooled to one vector. \textbf{b}, The 420 patients in the two top-ranked of the 50 retained coordinates, by label. \textbf{c}, Absolute posterior medians of the 50 coordinates under the horseshoe prior, in rank order; teal, the $k^*$ coordinates the walk retains. \textbf{d}, Log Bayes factor of each nested model against the label's marginal, per patient; the walk selects $k^*$, and the estimate is the value there. \textbf{e}, The estimate against the estimator refitted on 200 label permutations. \textbf{f}, Specific surprise of every tile of the slide in a, with the patient's fitted probability. \textbf{g}, Lower 90 percent bound of the estimate minus the resolution threshold (fixed-arm null plus numerical tolerance) (teal, left axis; filled when resolved) and usable recoverability (orange, right axis) against the number of patients. \textbf{h}, The resulting Recoverability Record. Nats.}
\label{fig:schematic}
\end{figure*}

Here we introduce PathMI, a Bayesian difference-of-entropies estimator of recoverability for binary states. A horseshoe prior\cite{carvalho2010horseshoe, vanderpas2014horseshoe} under P\'{o}lya-Gamma augmentation\cite{polson2013bayesian} orders the coordinates without a density estimate. A walk along the nested models that this order defines scores each by its Laplace marginal likelihood and selects the size with the largest score, carrying a step-up principle first used for Gaussian graphical models\cite{bhadury2023subho} to binary outcomes and to the estimation of information. The estimate is the log Bayes factor of the selected model against the label's marginal, per observation. Around the estimator we build a measurement protocol (Fig.~\ref{fig:schematic}): a permutation null in which the whole estimator is refitted, maximum-statistic tests for the selection of a representation, and an empirical numerical tolerance measured from refits that should return the same estimate. We apply it to four foundation models, two TCGA cohorts and three molecular states across 192 representations. Under mean pooling with a linear projection the fitted linear logit decomposes exactly into tile contributions, which yields maps of model-associated evidence (the specific surprise\cite{deweese1999how} of each tile, with credible intervals) and the number of tiles a slide must contribute to retain a specified fraction of the readout's whole-slide log-score gain. We distinguish three quantities. The represented information is $I(\bZ;Y)$, which PathMI estimates. The conditional information $I(\bZ;Y\mid\mathbf{C})$ is the part that remains given clinicopathologic covariates $\mathbf{C}$, and we estimate it empirically as the incremental recoverability beyond measured covariates. The usable information is the part a named family of readouts extracts in new patients\cite{xu2020usable}, which we estimate with every data-dependent transformation fitted in the training patients\cite{varma2006bias, kapoor2023leakage}. We report every contrast in units of the numerical tolerance, find the smallest evaluated number of patients at which a measurement meets an operational resolution criterion, as learning curves do for the training-set size of a classifier\cite{figueroa2012predicting}, and summarise each model and state as a Recoverability Record with an evidence status.

\section*{Results}

\subsection*{Recoverability exceeds its permutation null in every state}
\begin{figure*}
\centering
\includegraphics[width=\textwidth]{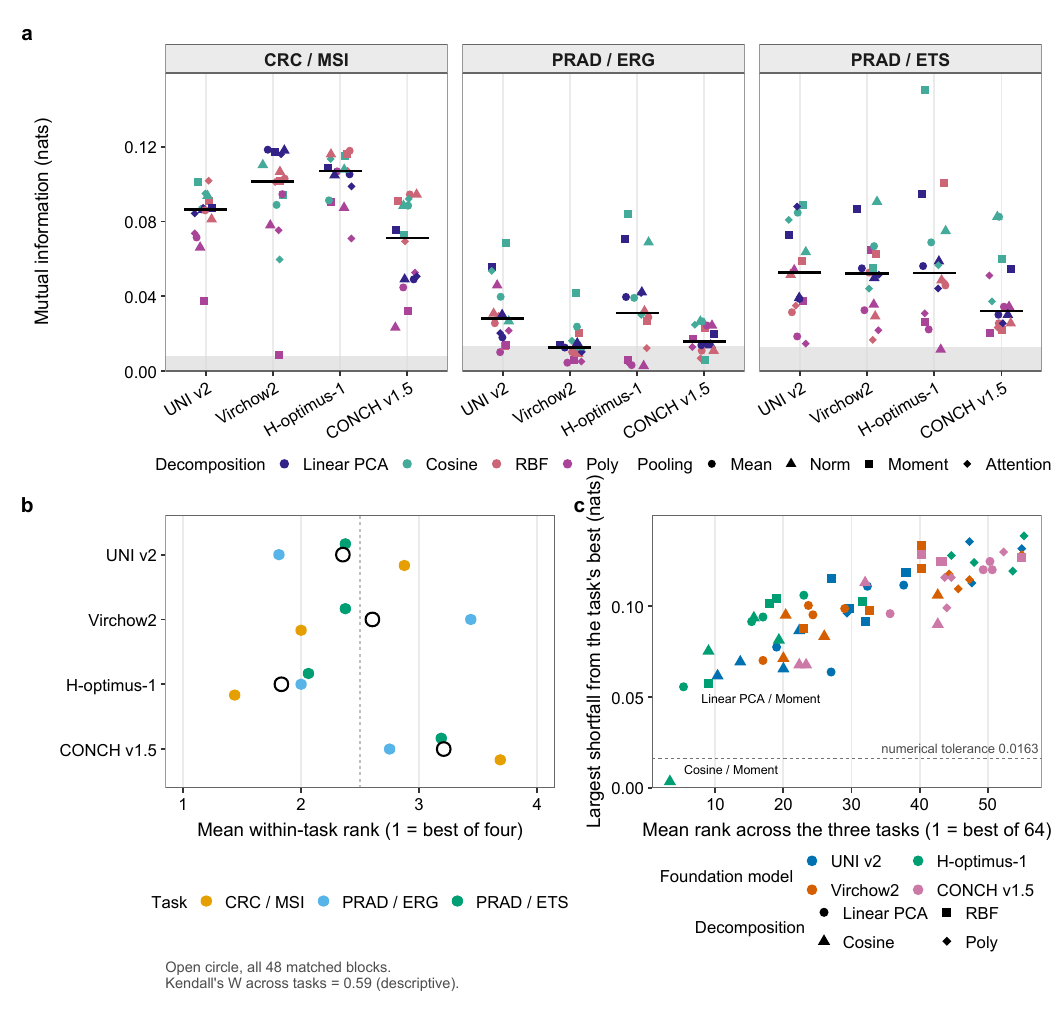}
\caption{\textbf{Four foundation models across the evaluated grid.}
\textbf{a}, All 192 estimates by task and model. Colour, decomposition; shape, pooling; black bar, median of the 16 cells; grey band, zero to the permutation null mean plus two null standard deviations. \textbf{b}, Mean within-task rank of each model over the 16 matched cells (1 is best of four), one point per task; open circle, mean rank over all 48 blocks; Kendall's $W$, agreement of the three tasks on the order (descriptive). \textbf{c}, The 64 configurations of model, decomposition and pooling by mean rank across tasks (1 is best of 64) against its largest shortfall from the task's best estimate; dashed line, the numerical tolerance of $0.0163$ nats for the vision-only models (Methods); labelled points, the best mean rank and the smallest largest shortfall. Nats.}
\label{fig:four}
\end{figure*}

We estimated recoverability across two cohorts, three states, four models (UNI v2\cite{chen2024uni}, Virchow2\cite{zimmermann2024virchow2}, H-optimus-1\cite{bioptimus2025hoptimus1} and CONCH v1.5\cite{lu2024conch, ding2025titan}), four pooling rules and four projections, 192 configurations in all (Methods). The unit of analysis is the patient. Rosters comprised 408 to 421 colorectal and 271 to 272 prostate patients per model, and the slides of a patient were pooled into one vector. Prevalences were 0.138 for MSI-high, 0.482 for ERG fusion and 0.607 for ETS fusion, with label entropies of 0.401, 0.692 and 0.670 nats. In all, 171 of 192 configurations exceeded their individual permutation nulls at nominal $p < 0.05$ (Fig.~\ref{fig:four}a, Table~\ref{tab:four}). The null, obtained by refitting the whole estimator within each of 200 label permutations, sat at 0.0028 nats in colorectal and 0.0041 to 0.0043 nats in prostate cancer (s.d. 0.0027 and 0.0044 to 0.0046), independent of the model. It is the finite-sample floor of a difference-of-entropies estimator and the reference for every comparison below. Because 139 configurations reached the smallest attainable $p$ value of $1/201$, $p$ values establish presence but do not rank, and we compare estimates directly. The largest estimates were 0.118 nats for MSI (Virchow2 with linear PCA and mean pooling, and H-optimus-1 with the RBF kernel and mean pooling), 0.084 nats for ERG fusion (H-optimus-1, cosine kernel PCA, moment pooling) and 0.150 nats for ETS fusion (H-optimus-1, cosine kernel PCA, moment pooling), that is 30, 12 and 22 percent of the label entropy. Each is the largest of 64 configurations in its state, chosen on the full cohort.

\begin{table}[t]
\centering
\caption{Recoverability by state and foundation model, a descriptive summary of the evaluated grid: roster size; cells of 16 above their individual permutation nulls at nominal $p < 0.05$; the largest of the 16 estimates and its share of the label entropy; the mean of the four selected-kernel estimates; and the mean within-task rank over the 16 matched cells (1 is best of four). Nats.}
\label{tab:four}
\footnotesize
\setlength{\tabcolsep}{4pt}
\begin{tabular}{llcccccc}
\toprule
Task & Model & $n$ & Above null & Maximum & \% of $H(Y)$ & Selected mean & Mean rank \\
\midrule
CRC/MSI & UNI v2 & 420 & 16 & 0.102 & 25 & 0.096 & 2.88 \\
 & Virchow2 & 421 & 16 & 0.118 & 30 & 0.117 & 2.00 \\
 & H-optimus-1 & 420 & 16 & 0.118 & 29 & 0.116 & 1.44 \\
 & CONCH v1.5 & 408 & 16 & 0.094 & 24 & 0.093 & 3.69 \\
\midrule
PRAD/ERG & UNI v2 & 272 & 15 & 0.068 & 10 & 0.052 & 1.81 \\
 & Virchow2 & 271 & 7 & 0.042 & 6 & 0.024 & 3.44 \\
 & H-optimus-1 & 272 & 11 & 0.084 & 12 & 0.059 & 2.00 \\
 & CONCH v1.5 & 271 & 11 & 0.027 & 4 & 0.025 & 2.75 \\
\midrule
PRAD/ETS & UNI v2 & 272 & 16 & 0.089 & 13 & 0.081 & 2.38 \\
 & Virchow2 & 271 & 16 & 0.091 & 14 & 0.074 & 2.38 \\
 & H-optimus-1 & 272 & 15 & 0.150 & 22 & 0.088 & 2.06 \\
 & CONCH v1.5 & 271 & 16 & 0.083 & 12 & 0.069 & 3.19 \\
\bottomrule
\end{tabular}

\end{table}

\subsection*{Model rankings depend on the molecular target and analytical representation}
Over the 48 matched blocks, one per combination of state, projection and pooling, the mean ranks of the four models were 1.83 for H-optimus-1, 2.35 for UNI v2, 2.60 for Virchow2 and 3.21 for CONCH v1.5 (Fig.~\ref{fig:four}b). H-optimus-1 had the larger estimate than UNI v2 in 34 of the 48 blocks (median difference 0.014 nats) and than Virchow2 in 31 (0.009 nats), and each of the other models exceeded CONCH v1.5 in 28 to 39 blocks (Supplementary Table~\ref{tab:pairwise}). UNI v2 and Virchow2 differed by a median of 0.006 nats. We treat these counts and the Friedman, Wilcoxon and analysis-of-variance statistics of Methods as descriptive summaries of the evaluated grid. The configurations reuse the same patients and the rosters differ between models, so the comparisons are not independent replications and do not rank the models in a population. Embedding width did not order the models. Virchow2, with the widest embedding, did not exceed UNI v2, and CONCH v1.5, the narrowest, had the lowest mean rank. The order also changed with the state. H-optimus-1 exceeded UNI v2 in 15 of 16 matched cells for MSI (median 0.018 nats) but in 9 of 16 for ERG fusion and 10 of 16 for ETS fusion, and for ERG fusion UNI v2 had the better mean rank (1.81 against 2.00). The states agreed only partly on the order (Kendall's $W = 0.59$). A fixed-effects analysis of variance of the grid shows a model-by-state interaction ($F_{6,135} = 4.2$) and a smaller model-by-projection interaction ($F_{9,135} = 2.5$). Most of these differences are small relative to the numerical tolerance, which we measure below.

\subsection*{Projection and pooling vary the estimate as much as the model}
\begin{figure*}
\centering
\includegraphics[width=\textwidth]{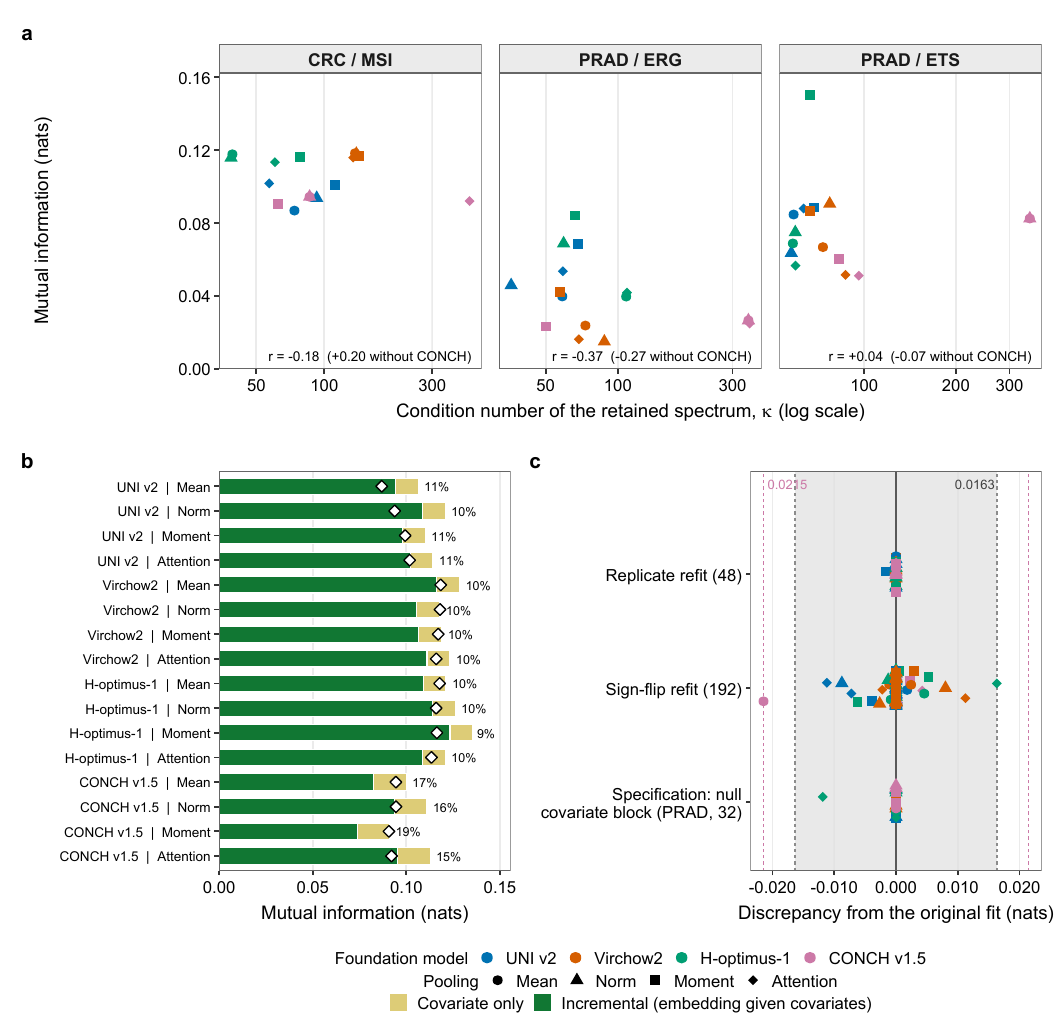}
\caption{\textbf{Conditioning, covariates and numerical tolerance across the four models.}
\textbf{a}, Selected-kernel estimate against the condition number $\kappa$ of the retained spectrum (log scale), 16 selected cells per task; $r$, Pearson correlation over the 16 cells and, in brackets, over the 12 cells of the three vision-only models. \textbf{b}, Incremental decomposition for CRC/MSI, one row per model and pooling: covariate-only part (yellow) and incremental embedding part given covariates (green) of the combined estimate; open diamond, embedding-only estimate; percentage, covariate share. \textbf{c}, Discrepancy from the original fit after a replicate refit with an independent random-number stream (48 arms) and after a refit with the projection recomputed by an independent routine (sign-flip refit, 192 cells), and, as a sensitivity to model specification, after a covariate block carrying no information is added (32 prostate arms; not part of the tolerance). Shaded band, the numerical tolerance of $0.0163$ nats, the largest numerical discrepancy over the three vision-only models; pink lines, $0.0215$ nats for CONCH v1.5. The tolerance does not cover the chain-seed instability of one CONCH v1.5 configuration (0.032 to 0.104 nats; Results). Nats.}
\label{fig:cond}
\end{figure*}

Under an additive model the foundation model accounts for 7 to 31 percent of the within-state variance of the estimate, the projection for 25 to 37 percent and pooling for 1 to 12 percent, with a residual of 37 to 47 percent from the interactions (Supplementary Table~\ref{tab:var}). Within a single model, varying only pooling and projection moved the estimate across 0.02 to 0.14 nats, comparable to the largest difference between models in the same state. Cosine kernel PCA ranks first among projections (mean rank 1.73 of 4), linear PCA second (2.29), the RBF kernel third (2.60) and the polynomial kernel last (3.38). Moment pooling ranks first among pooling rules (2.00) and untrained random attention last (2.96). Untrained random attention was the best rule in only 1 of 12 state-by-model combinations. Its weights are random, so this arm does not test trained attention pooling. A model contrast could also reflect the numerical conditioning of the design instead of the representation, so we recorded the condition number $\kappa$ of the retained spectrum for every selected configuration, a quantity that depends only on the embedding and the projection (Fig.~\ref{fig:cond}a, Supplementary Table~\ref{tab:cond}). Conditioning does not explain the contrasts. Across the 16 selected cells of each state the estimate and $\kappa$ are weakly or negatively correlated ($r = -0.18$, $-0.37$ and $+0.04$), and H-optimus-1, the model with the best ranks, has well-conditioned projections (mean $\kappa$ of 54 to 86). CONCH v1.5 has the highest $\kappa$ in every state (mean 168 to 276), which we take into account when its estimates are read against the numerical tolerance below.

\subsection*{Selection of the projection and of the recorded configuration}
Within each combination of cohort, state, model and pooling we selected the projection with the largest estimate, tested against the maximum statistic over the four candidates under a joint permutation. Of the 48 selected arms, 40 attained the smallest attainable max-T $p$ value and 46 had max-T $p < 0.05$. Cosine kernel PCA was selected in 27 arms, linear PCA in 11, the RBF kernel in 8 and the polynomial kernel in 2. The selected projection depends on the state. The angular kernel was selected in 23 of the 32 prostate arms, whereas in colorectal cancer the RBF kernel (7 arms) and linear PCA (5) were selected more often than the cosine kernel (4). The Recoverability Record of each model and state uses the largest of all 16 pooling and projection estimates, chosen on the full cohort. We therefore also tested that estimate against the maximum over the 16 configurations, under the same 200 permutations, which all 16 share (Methods). The joint $p$ value was $1/201 = 0.005$ for ten of the twelve pairs, 0.015 for Virchow2 with ERG fusion and 0.040 for CONCH v1.5 with ERG fusion (Table~\ref{tab:record}). This test adjusts detection within each pair. It does not adjust across the twelve pairs, and it does not correct the magnitude of the selected estimate. Selection by maximum inflates the selected estimate by about one null standard deviation (0.004 nats), which neither max-T test removes. The model contrasts are differences of two selected estimates, in which this inflation may partly cancel.

\subsection*{Measured incremental recoverability persists after covariate adjustment}
We fitted every selected configuration on the clinicopathologic covariates alone, on the embedding alone and on both, and defined the incremental recoverability beyond measured covariates as the gain from adding the embedding to the covariates (Fig.~\ref{fig:cond}b, Supplementary Table~\ref{tab:inc}). In colorectal cancer, specimen size and AJCC stage carried 0.012 nats about MSI under the three vision-only models (the quantity depends only on the covariates and the label, and the three agree to 0.0002 nats) and 0.017 nats on the smaller CONCH v1.5 roster. These covariates account for 9 to 11 percent of the combined estimate under the vision-only models, and the incremental estimates run from 0.094 to 0.123 nats, with H-optimus-1 carrying the most. Covariate and embedding contributions are additive to within the numerical tolerance in every arm (largest departures 0.015 nats under UNI v2 and 0.017 under CONCH v1.5). In prostate cancer, the covariate-only estimate from specimen size and reviewed Gleason sum was zero in all 32 arms, because no covariate model had a higher marginal likelihood than the intercept-only model. We therefore extended the set with scanning batch and tumour purity (Supplementary Table~\ref{tab:prad_cov}). Adding purity left the covariate-only estimate at zero under every model. One batch of 36 patients, in which 31 percent of tumours carry the ERG fusion against 51 percent elsewhere, is selected in the covariate-only fits for ERG fusion and carries 0.002 nats about it. For ETS fusion the covariate-only estimate stayed at zero with batch included. With all four covariates in the model, the incremental recoverability at the best arms of UNI v2 and H-optimus-1 is 0.066 and 0.082 nats for ERG fusion and 0.089 and 0.150 nats for ETS fusion. Measured incremental recoverability persists after adjustment for the evaluated covariates. A zero covariate-only estimate means that the walk found no evidence for the covariates in these patients. It does not show that confounding is absent, and it is not an invariance of the representation to the covariates. We report the batch component because a classifier trained on these slides could absorb it without notice.

\subsection*{Every contrast is reported in units of the numerical tolerance}
Two numerical checks in the design measure the variation of the estimator without simulation (Fig.~\ref{fig:cond}c). First, the embedding-only estimate of the incremental analysis repeats the selected estimate with an independent random-number stream. Second, refitting a cell after its projection is recomputed by an independent routine, which can flip the sign of a coordinate, should return the same estimate. The first held to machine precision in 47 of 48 arms and to 0.0016 nats in the last. The second held in 170 of 192 cells, with a 95th percentile of 0.005 nats. Its largest discrepancy was 0.011 nats under UNI v2 and under Virchow2, 0.016 under H-optimus-1 and 0.021 under CONCH v1.5. These departures are Monte Carlo variation of the horseshoe ranking near ties, which the walk can turn into a different $k^*$. We take the empirical numerical tolerance $\epsilon_{\mathrm{tol}}$ as the largest of these discrepancies in each model group, 0.0163 nats for the three vision-only models and 0.0215 nats for CONCH v1.5. The tolerance is specific to this protocol and is not a universal error bound. In particular, it does not cover one CONCH v1.5 configuration (polynomial kernel, moment pooling, MSI), whose estimate moves from 0.032 to 0.104 nats across chain seeds, and we flag that arm separately. A third check, adding a covariate block that carries no information in prostate cancer, changed the estimate in 1 of 32 arms (by 0.012 nats). We report it as a sensitivity to model specification and keep it out of the tolerance. We report every contrast as $\Delta I/\epsilon_{\mathrm{tol}}$, beside its half-sampling standard error (Methods, Supplementary Table~\ref{tab:resolution}). On this scale most model contrasts are below one tolerance unit. Over the 48 matched blocks H-optimus-1 exceeds UNI v2 by 0.9 units and Virchow2 by 0.6, UNI v2 exceeds Virchow2 by 0.3, and only H-optimus-1's margin over CONCH v1.5 reaches 1.0 unit. Within states, H-optimus-1's margin over UNI v2 is 1.1 units for MSI over the matched cells, 0.1 for ERG fusion and 0.7 for ETS fusion, and at the best arms the same contrasts are 0.3 to 1.3 half-sampling standard errors. The projection produces substantial variation across the evaluated grid. The cosine kernel exceeds the polynomial kernel by 2.0 units and linear PCA exceeds it by 1.2, whereas the cosine kernel's margins over linear PCA (0.7) and the RBF kernel (0.8) and every pooling contrast (0.0 to 0.2) fall below one unit. The selection inflation is 0.2 units, the covariate block 0.7 for MSI and the batch block 0.1 for ERG fusion, and the largest estimate of each state stands 5 to 9 units above its null. The tolerance also prices a reference configuration (Fig.~\ref{fig:four}c). H-optimus-1 with cosine kernel PCA and moment pooling has the best mean rank (3.3 of 64) and is never more than 0.004 nats (0.2 units) below the best configuration of any state. This configuration provides a promising reference within the evaluated cohorts. Patient sampling is the larger source of uncertainty, 1.8 tolerance units at the median over the selected arms, so a contrast has to exceed both the tolerance and the sampling error.

\subsection*{The fitted linear logit decomposes exactly into tile contributions}
\begin{figure*}
\centering
\includegraphics[width=\textwidth]{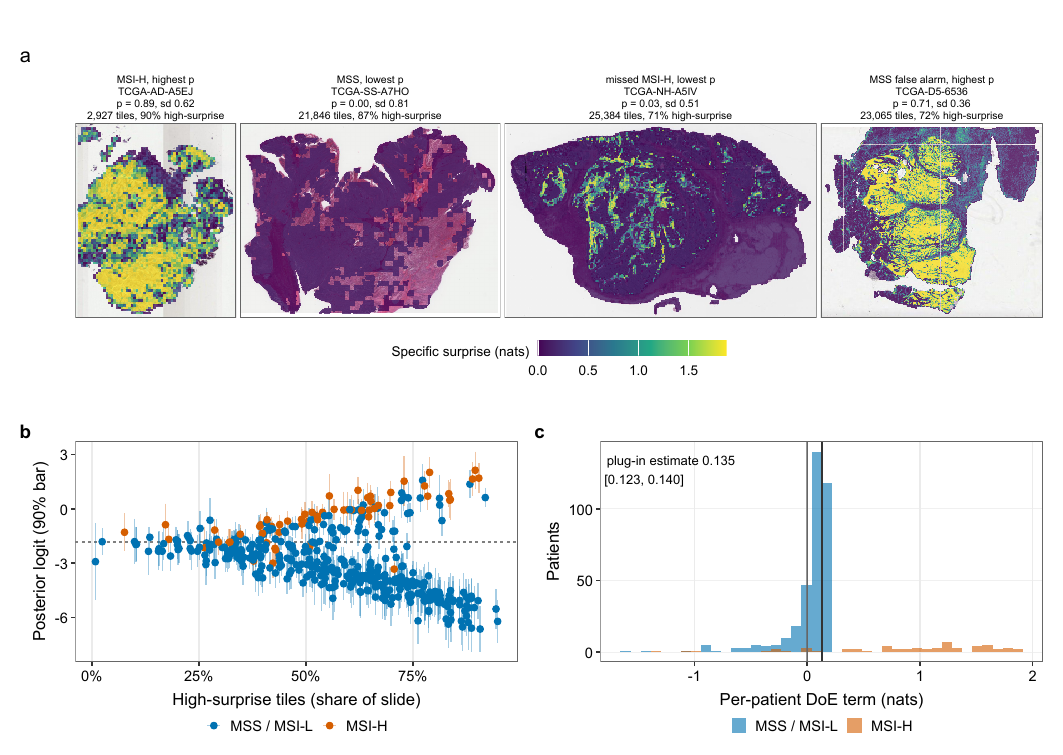}
\caption{\textbf{Tile-level model-associated evidence maps for microsatellite instability under H-optimus-1.}
\textbf{a}, The MSI-high slide with the highest fitted probability, the MSS slide with the lowest, the MSI-high slide with the lowest (missed) and the MSS slide with the highest (false alarm), chosen among the slides with a compact tissue footprint (tiles filling at least 35 percent of a bounding box with aspect ratio within two, 285 of 428 slides) and cropped to the tissue, each tile coloured by the posterior mean of its specific surprise over the thumbnail (scale clipped at the 99th percentile of 4.78 million tiles); titles give the fitted probability $p$, the posterior standard deviation of the patient's logit, the tile count and the share of high-surprise tiles under the thresholding rule of Methods. \textbf{b}, Every slide's posterior logit with 90 percent bar against its high-surprise share, by label; dashed line, the logit of the prevalence. \textbf{c}, Per-patient difference-of-entropies terms by label; line and band, posterior median and 90 percent interval of the plug-in estimate. These maps are derived from in-sample fitted readouts. Specific surprise quantifies the magnitude of a change in fitted belief, in either direction, rather than independently validated local molecular state. Nats.}
\label{fig:tiles_crc}
\end{figure*}

\begin{figure*}
\centering
\includegraphics[width=\textwidth]{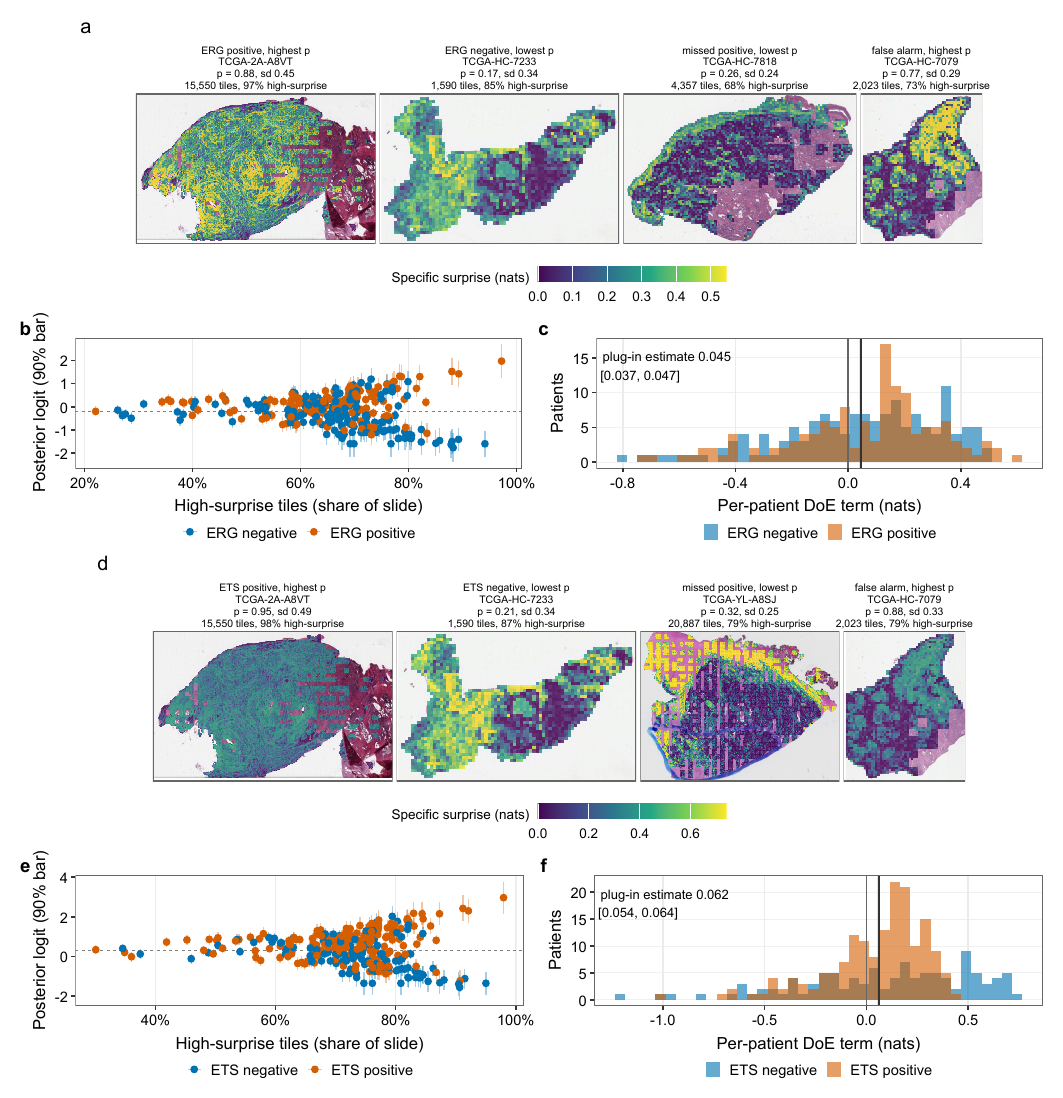}
\caption{\textbf{Tile-level model-associated evidence maps for ERG fusion (a to c) and ETS fusion (d to f) under H-optimus-1.} Each state is shown in the layout of Fig.~\ref{fig:tiles_crc}: four example slides (positive with the highest fitted probability, negative with the lowest, missed positive, false alarm), chosen among the 215 of 298 slides with a compact tissue footprint and cropped to the tissue and coloured by the posterior mean of the tile's specific surprise (scale clipped at the state's 99th percentile of 4.11 million tiles), then every slide's posterior logit against its high-surprise share, and the per-patient difference-of-entropies terms with the posterior median and 90 percent interval of the plug-in estimate. These maps are derived from in-sample fitted readouts. Specific surprise quantifies the magnitude of a change in fitted belief, in either direction, rather than independently validated local molecular state. Nats.}
\label{fig:tiles_prad}
\end{figure*}

Under mean pooling with linear PCA the fitted logit of a patient is exactly an average of per-tile contributions (Methods), and we computed that contribution, its specific surprise and its Laplace-posterior interval for every H-optimus-1 tile, 4.78 million on 428 colorectal slides and 4.11 million on 298 prostate slides. Rebuilding the projection reproduced the stored matrix to machine precision, and refitting reproduced the stored estimates exactly (0.105, 0.040 and 0.056 nats for MSI, ERG and ETS fusion). The mean over a patient's slides of each slide's tile-mean logit reproduced the patient's logit to $2\times 10^{-6}$. Fig.~\ref{fig:tiles_crc}a shows four colorectal slides chosen by fitted probability. In the MSI-high slide with the highest probability ($p = 0.89$) the specific surprise is high across the tumour, and 90 percent of tiles are high-surprise tiles under the specified thresholding rule. In the MSS slide with the lowest ($p = 0.001$) the tiles agree as strongly on the other state (87 percent high-surprise), because the specific surprise measures how far a tile moves the fitted belief from the prevalence in either direction. The two misclassified slides carry fewer high-surprise tiles, 71 percent for the missed MSI-high slide ($p = 0.04$) and 72 percent for the false alarm ($p = 0.71$). The prostate maps (Fig.~\ref{fig:tiles_prad}) show the same pattern: the misclassified slides carry 68 and 73 percent high-surprise tiles against 85 to 97 percent for ERG fusion, and 79 percent against 87 to 98 percent for ETS fusion. Across slides, the high-surprise share is similar in the two label classes and tracks how far the fitted readout moves from the prevalence. In colorectal cancer it correlates with the posterior logit at Spearman $\rho = -0.43$, because the slides the model is most certain about are MSS slides whose every tile says so; in prostate cancer the correlation is weak ($-0.12$ and $-0.07$). The posterior standard deviation of the logit averages 0.51 for MSI, 0.18 for ERG and 0.19 for ETS fusion and is uncorrelated with the within-slide dispersion of tile contributions, so the two reliability statistics are complementary. The per-patient difference-of-entropies terms show which patients the in-sample plug-in estimate draws on: a median of 1.09 nats for MSI-high patients against 0.11 for MSS, so the information about MSI is carried by the positive class. The fusion terms are small in both classes (medians 0.13 and 0.07 nats for ERG fusion, 0.12 and 0.17 for ETS fusion), so that information is spread thinly over patients. The plug-in estimate, the mean of these terms under the fitted likelihood (0.143, 0.048 and 0.064 nats), has posterior median 0.135 nats (90 percent interval 0.123 to 0.140) for MSI, 0.045 (0.037 to 0.047) for ERG and 0.062 (0.054 to 0.064) for ETS fusion. The interval lies below the plug-in point because the maximum a posteriori fit maximises the in-sample likelihood, and it conditions on the selected model.


\subsection*{Usable recoverability with every transformation fitted in the training patients}
\begin{figure*}
\centering
\includegraphics[width=\textwidth]{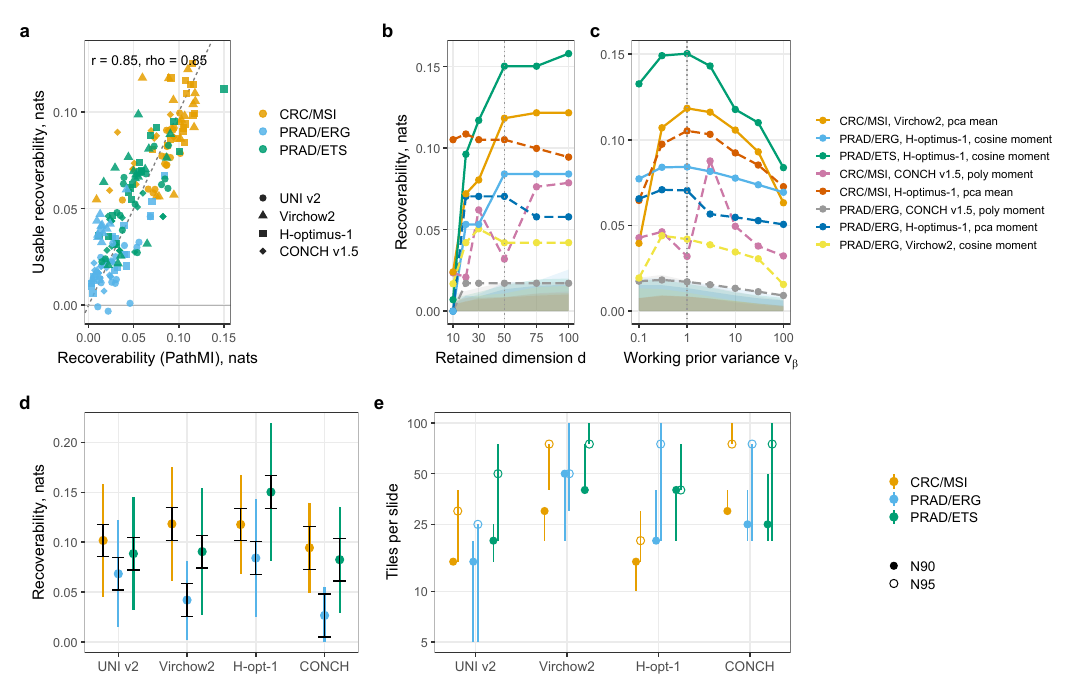}
\caption{\textbf{Usable recoverability and robustness of the estimator.}
\textbf{a}, Cross-fitted usable recoverability under the ridge readout, with the standardisation, projection and penalty fitted in each training fold, against the PathMI estimate for all 192 cells; colour, state; shape, model; dashed line, identity. \textbf{b}, Estimate against retained dimension $d$ for the three primary (solid) and five difficult (dashed) configurations, with the permutation band (null mean $\pm$ 2 s.d.) at each $d$; dotted line, $d = 50$. \textbf{c}, The same against the working prior variance $v_\beta$; dotted line, $v_\beta = 1$. \textbf{d}, Recorded estimate of every model and state with its 90 percent half-sampling interval (coloured) and the numerical tolerance of its model group (black). \textbf{e}, $N_{90}$ (filled) and $N_{95}$ (open) tiles per slide under each model's fixed linear readout (mean pooling, linear PCA), with 90 percent intervals over resamples of the tile draws. Nats.}
\label{fig:robust}
\end{figure*}

PathMI measures the information a representation carries in the patients at hand, and whether a new patient yields that information depends on a readout. For every cell we therefore estimated the cross-fitted usable recoverability, the out-of-patient log-likelihood gain of a readout fitted on other patients (Methods, Fig.~\ref{fig:robust}a, Supplementary Table~\ref{tab:usable}). Within each training fold we refitted the column standardisation, the projection and the ridge penalty, and every fold holds whole patients, so that no held-out patient informed any step of the readout. Under this ridge logistic readout the usable recoverability tracks the estimate across the 192 cells ($r = 0.85$). At the best configuration of each state it reaches 0.106 nats for MSI (out-of-patient AUC 0.87), 0.067 for ERG fusion (0.70) and 0.112 for ETS fusion (0.76), against estimates of 0.118, 0.084 and 0.150. Fitting the projection inside the folds changed the usable recoverability by a median of $+0.002$ nats relative to a projection fitted once on all patients (interquartile range $-0.002$ to $+0.007$). The difference between the two preprocessing protocols was small relative to the reported numerical tolerance in most evaluated configurations (189 of 192 cells).

The usable recoverability exceeded the estimate in 106 cells, which is consistent with the conservative bias of the estimator in simulation. Over the 48 blocks the mean ranks of the models on the usable recoverability are 1.69 for H-optimus-1, 1.85 for Virchow2, 3.19 for UNI v2 and 3.27 for CONCH v1.5, a descriptive summary of the grid. For ERG fusion, UNI v2 has the better rank on the estimate over the matched cells but yields less of its information in new patients than H-optimus-1 and Virchow2 (0.046 against 0.067 and 0.060 nats at the best arms). Thus, for the state whose evidence is spread most thinly over patients, the model with the largest estimate and the model with the largest usable recoverability can differ. Under the estimator's own readout, refitted together with the projection in each fold, the usable recoverability is lower (a median of 0.54 of the estimate for MSI, 0.31 for ETS fusion and 0.20 for ERG fusion over the 192 cells). We read this readout as a measurement device, since its walk charges an Occam factor that a predictor does not need.

\subsection*{The conclusions survive the retained dimension, the working prior and resampling of patients}
We varied three assumptions of the estimator on the best configuration of each state and on five deliberately difficult configurations (Methods; Fig.~\ref{fig:robust}b to d; Supplementary Tables~\ref{tab:dimension} to~\ref{tab:subsampling}). Rebuilding the projection at $d = 10$ to 100, the estimate of every primary configuration rises with $d$ and levels off from the $d = 50$ used throughout (0.118 nats at 50 against 0.122 at 100 for MSI, 0.084 at every $d$ from 50 to 100 for ERG fusion, and 0.150 at 50 against 0.158 at 100 for ETS fusion). The permutation floor rises from 0.001 to 0.007 nats, and every primary configuration stays above its floor at every $d$ from 20 upward. The configuration nearest the floor (CONCH v1.5, polynomial kernel, moment pooling, ERG fusion) is at its null at $d = 10$ and above its null mean from $d = 20$ (permutation $p$ from 0.020 to 0.050). Over the working prior the estimate sits on a plateau, above 0.9 of its $v_\beta = 1$ value for $v_\beta$ from 0.3 to 3, and declines for $v_\beta \geq 10$ as the Occam penalty grows, with the signal above the null at every value. Five horseshoe chain seeds leave seven of the eight configurations within 0.005 nats. The exception, CONCH v1.5 with the polynomial kernel and moment pooling for MSI, moves from 0.032 to 0.104 nats as the walk switches between 50 and 7 coordinates. We flag this Monte Carlo instability beside its estimate, since it lies outside the numerical tolerance. The basic-binomial size prior returns 0.73 to 1.56 of the default estimate and keeps the order of the configurations within each state. Half-sampling gives delete-$d$ jackknife standard errors of 0.015 to 0.042 nats over the 57 arms (median 0.028) and 90 percent intervals of 0.061 to 0.175 nats for MSI, 0.025 to 0.143 for ERG fusion and 0.081 to 0.219 for ETS fusion at the best configurations, all clear of the null. The bootstrap with replacement is not usable for this estimator: duplicated patients double-count evidence in the marginal likelihood, the walk admits up to all 50 coordinates, and the resampled estimates sit a median of 0.045 nats above the point estimate (from $-0.006$ to $+0.075$ over the 57 arms; Supplementary Table~\ref{tab:subsampling}). We therefore use half-sampling for every interval in this study.

\subsection*{The tissue-sampling burden of the fixed linear readout}
Under each model's fixed linear readout (mean pooling, linear PCA) we recomputed every patient's logit from $m$ random tiles per slide and read off $N_q$, the tiles needed to retain a fraction $q$ of the fixed linear readout's whole-slide in-sample plug-in log-score gain (Methods, Fig.~\ref{fig:robust}e, Supplementary Fig.~\ref{fig:burden}, Supplementary Table~\ref{tab:burden}). For MSI, UNI v2 and H-optimus-1 reach 90 percent at $N_{90} = 15$ tiles, 0.19 to 0.25 mm$^2$ of tissue, and 95 percent at 20 to 30 tiles, whereas Virchow2 and CONCH v1.5 need 30 and 75. The fusion states are as demanding or more: $N_{90}$ is 15, 50, 20 and 25 tiles for ERG fusion under UNI v2, Virchow2, H-optimus-1 and CONCH v1.5, and 20, 40, 40 and 25 for ETS fusion, with $N_{95}$ up to 75. The order is moderately robust to the tile draw. Over 2,000 resamples of the 20 draws the ranking of the twelve pairs has Kendall's $W = 0.74$, UNI v2 needs no more tiles than Virchow2 in every state (probability 1.00) and the fewest or joint fewest in all three, and under H-optimus-1 MSI is less demanding than both fusions with probability 1.00. Under UNI v2, in contrast, MSI and ERG fusion tie (probability 0.45 that MSI needs no more tiles). In tissue area the burden of CONCH v1.5 is the largest, 1.6 to 2.0 mm$^2$ for $N_{90}$ against 0.19 to 0.63 for the vision-only models. The burden does not follow the estimate. Virchow2 has the largest whole-slide plug-in estimate for MSI, yet its linear readout needs twice as many tiles as that of H-optimus-1 to retain 90 percent of it. The tissue a readout needs is thus a second quantity on which representations can be compared.

\subsection*{A Recoverability Record for every model and state}
Table~\ref{tab:record} summarises each of the twelve measurements as a record: the provenance of the representation and the measured quantities with their nulls, numerical tolerance, patient-resampling interval, incremental and usable counterparts and sampling burden (Methods). The recorded configuration of each pair was selected on the full cohort, so its sampling interval and usable recoverability are conditional on that configuration. Read as a record, a pair of model and state is more than its estimate. H-optimus-1 for ETS fusion has the largest estimate of the twelve (0.150 nats, 22 percent of the label entropy) and the largest usable recoverability (0.112 nats, AUC 0.76), and its incremental recoverability beyond size, grade, batch and purity equals the estimate. For MSI, the estimates of Virchow2 and H-optimus-1 (both 0.118 nats) differ by less than the evaluated numerical tolerance, and the fixed linear readout of H-optimus-1 retains 90 percent of its whole-slide log-score gain from half as many tiles (15 against 30). UNI v2 for ERG fusion carries 0.068 nats and yields 0.046 in new patients, while Virchow2 carries less (0.042) and yields more (0.060). CONCH v1.5 carries 0.027 to 0.094 nats with a tolerance 1.3 times wider. Across the twelve records the usable recoverability is 0.56 to 1.42 of the estimate (median 0.84) and the incremental recoverability 0.91 to 1.00 (median 0.99). Each record also carries an evidence status. A record is resolved when the lower 90 percent bound of its estimate exceeds the fixed-arm permutation null plus the numerical tolerance (Methods). Nine of the twelve records are resolved, and the next two subsections describe the sample sizes behind each status and the three records that are unresolved.

\begin{table*}[t]
\centering
\caption{\textbf{Recoverability Record for the four foundation models and three states.} Provenance: Trident feature keys \texttt{uni\_v2}, \texttt{virchow2}, \texttt{hoptimus1} and \texttt{conch\_v15}; tiles at 20X (about 0.5 microns per pixel) of 256, 224, 224 and 512 pixels; embedding widths 1536, 2560, 1536 and 768; covariates size and AJCC stage (CRC) or size, Gleason sum, scanning batch and purity (PRAD). Measurement: $n$, patients; $H(Y)$; $\widehat I$, the model's largest estimate over its 16 configurations, in the configuration named in the last column; share of $H(Y)$; $I_{\mathrm{null}}$, mean $\pm$ s.d. of the fixed-arm permutation null of that configuration, which is the null used for the evidence status; $p_{\max 16}$, joint-permutation $p$ value of $\widehat I$ against the maximum over the 16 configurations of the pair (detection within the pair only); $\epsilon_{\mathrm{tol}}$, numerical tolerance of the model group; 90 percent half-sampling interval; $I_{\mathrm{adj}}$, incremental recoverability beyond the measured covariates; $I_{\mathrm{usable}}$, cross-fitted usable recoverability under the ridge readout with the projection refitted in each training fold, and its out-of-patient AUC; $N_{90}$ and $N_{95}$, tiles per slide needed to retain 90 and 95 percent of the whole-slide in-sample plug-in log-score gain of the model's fixed mean-pooling, linear-PCA readout, which is not necessarily the recorded configuration; status, resolved when the lower 90 percent bound exceeds $I_{\mathrm{null}} + \epsilon_{\mathrm{tol}}$; $N_{\mathrm{evidence}}$, the smallest evaluated sample size satisfying the operational resolution criterion on the grid 50, 100, 150, 200, $\lfloor n/2\rfloor$ and $n$ ($>n$, not satisfied at any evaluated size). Last row, negative control: the H-optimus-1 colorectal arm with permuted MSI labels. Configurations were selected using the full cohort. Sampling intervals and cross-fitted usable recoverability are configuration-conditional and do not account for selection of the winning configuration. Tissue-sampling quantities refer to the fixed mean-pooling, linear-PCA readout. Nats.}
\label{tab:record}
\scriptsize
\setlength{\tabcolsep}{2.2pt}
\resizebox{\textwidth}{!}{\begin{tabular}{llcccccccccccccccl}
\toprule
State & Model & $n$ & $H(Y)$ & $\widehat I$ & \%$H$ & $I_{\mathrm{null}}$ & $p_{\max 16}$ & $\epsilon_{\mathrm{tol}}$ & 90\% CI & $I_{\mathrm{adj}}$ & $I_{\mathrm{usable}}$ & AUC & $N_{90}$ & $N_{95}$ & Status & $N_{\mathrm{evidence}}$ & Projection/pooling \\
\midrule
CRC/MSI & UNI v2 & 420 & 0.401 & 0.102 & 25 & 0.003$\pm$0.003 & 0.005 & 0.0163 & 0.045 to 0.158 & 0.102 & 0.079 & 0.82 & 15 & 30 & resolved & 420 & RBF/attention \\
 & Virchow2 & 421 & 0.401 & 0.118 & 30 & 0.003$\pm$0.003 & 0.005 & 0.0163 & 0.061 to 0.175 & 0.116 & 0.106 & 0.87 & 30 & 75 & resolved & 421 & linear/mean \\
 & H-optimus-1 & 420 & 0.401 & 0.118 & 29 & 0.003$\pm$0.003 & 0.005 & 0.0163 & 0.068 to 0.167 & 0.109 & 0.099 & 0.85 & 15 & 20 & resolved & 420 & RBF/mean \\
 & CONCH v1.5 & 408 & 0.400 & 0.094 & 24 & 0.003$\pm$0.002 & 0.005 & 0.0215 & 0.049 to 0.140 & 0.094 & 0.087 & 0.81 & 30 & 75 & resolved & 408 & RBF/norm \\
\addlinespace[2pt]
PRAD/ERG & UNI v2 & 272 & 0.692 & 0.068 & 10 & 0.004$\pm$0.005 & 0.005 & 0.0163 & 0.015 to 0.122 & 0.066 & 0.046 & 0.67 & 15 & 25 & unresolved & $>n$ & cosine/moment \\
 & Virchow2 & 271 & 0.692 & 0.042 & 6 & 0.004$\pm$0.006 & 0.015 & 0.0163 & 0.002 to 0.082 & 0.040 & 0.060 & 0.70 & 50 & 50 & unresolved & $>n$ & cosine/moment \\
 & H-optimus-1 & 272 & 0.692 & 0.084 & 12 & 0.004$\pm$0.005 & 0.005 & 0.0163 & 0.025 to 0.143 & 0.082 & 0.067 & 0.70 & 20 & 75 & resolved & 272 & cosine/moment \\
 & CONCH v1.5 & 271 & 0.693 & 0.027 & 4 & 0.004$\pm$0.005 & 0.040 & 0.0215 & 0.000 to 0.056 & 0.024 & 0.022 & 0.63 & 25 & 75 & unresolved & $>n$ & cosine/mean \\
\addlinespace[2pt]
PRAD/ETS & UNI v2 & 272 & 0.670 & 0.089 & 13 & 0.004$\pm$0.004 & 0.005 & 0.0163 & 0.032 to 0.145 & 0.089 & 0.083 & 0.74 & 20 & 50 & resolved & 272 & cosine/moment \\
 & Virchow2 & 271 & 0.671 & 0.091 & 14 & 0.004$\pm$0.005 & 0.005 & 0.0163 & 0.027 to 0.154 & 0.091 & 0.089 & 0.73 & 40 & 75 & resolved & 271 & cosine/norm \\
 & H-optimus-1 & 272 & 0.670 & 0.150 & 22 & 0.004$\pm$0.004 & 0.005 & 0.0163 & 0.081 to 0.219 & 0.150 & 0.112 & 0.76 & 40 & 40 & resolved & 272 & cosine/moment \\
 & CONCH v1.5 & 271 & 0.669 & 0.083 & 12 & 0.004$\pm$0.004 & 0.005 & 0.0215 & 0.029 to 0.136 & 0.083 & 0.046 & 0.69 & 25 & 75 & resolved & 271 & cosine/mean \\
\addlinespace[2pt]
\midrule
Control & H-optimus-1 & 420 & 0.401 & 0.007 & 2 & 0.003$\pm$0.003 & -- & 0.0163 & 0.000 to 0.016 & -- & $-$0.001 & 0.50 & -- & -- & unresolved & $>n$ & RBF/mean \\
\bottomrule
\end{tabular}
}
\end{table*}

\subsection*{The smallest evaluated sample size satisfying the operational resolution criterion}
Fig.~\ref{fig:evidence}a,b reports, for the twelve recorded arms, the margin of the estimate over its resolution threshold and the usable recoverability as functions of the number of patients. At $n = 50$, 100, 150 and 200 and at half the cohort we drew 50 label-stratified subsamples of patients and refitted the projection, the estimator, a permutation null and the in-fold usable readout on each (Methods). The patient-sampling standard error at $n$ is the spread of the subsample estimates with a finite-population correction. We call a measurement resolved at $n$ when the lower 90 percent bound of the estimate exceeds the null at that $n$ plus the numerical tolerance, and we define $N_{\mathrm{evidence}}$ as the smallest evaluated sample size satisfying this operational resolution criterion. Resolution was achieved only at the largest evaluated sample size. Every resolved record meets the criterion at its full roster of 271 to 421 patients and at no smaller size on the grid. At 200 patients the closest is H-optimus-1 for MSI, whose lower bound (0.009 nats) falls short of its threshold (0.023 nats).

At 50 patients no arm is resolved. The estimate (0.034 to 0.058 nats) sits at its own null (0.029 to 0.050 nats), the walk selects a single coordinate in most subsamples, and the usable recoverability is within 0.01 nats of zero. From 100 patients onward the usable recoverability rises with $n$ in every recorded arm, and it stays at or below 0.046 nats only for UNI v2 and CONCH v1.5 on ERG fusion and CONCH v1.5 on ETS fusion. A rising usable curve under an unresolved estimate suggests that more patients may resolve the measurement, and a flat low curve suggests persistently low recoverability under the representation. Neither pattern proves patient limitation or the absence of signal. The curves are specific to these cohorts, the protocol and the retained dimension, and the estimates at $n \leq 200$ carry the small-sample conservatism of the estimator.

\subsection*{What an unresolved record says}
Three of the twelve records are unresolved at the available number of patients, all for ERG fusion (Fig.~\ref{fig:evidence}c, Table~\ref{tab:record}). UNI v2 has $\widehat I = 0.068$ nats with a 90 percent interval of 0.015 to 0.122 against a threshold of 0.020. Virchow2 has 0.042 nats (0.002 to 0.082, threshold 0.021), and CONCH v1.5 has 0.027 nats (0 to 0.056, threshold 0.026). Each estimate lies above its fixed-arm permutation null ($p \leq 0.01$) and above the maximum over its 16 configurations ($p_{\max 16} = 0.005$, 0.015 and 0.040), and each lower bound falls short of the null plus the numerical tolerance. The usable recoverability tells the three apart. For Virchow2 a ridge readout extracts 0.060 nats about ERG fusion in new patients (AUC 0.70) and for UNI v2 0.046 nats (AUC 0.67), and both curves are still rising at the full cohort, which suggests that these records may be limited by the number of patients. For CONCH v1.5 the usable recoverability is 0.022 nats and the curve stays low, which suggests low recoverability under this representation.

As a negative control we permuted the MSI labels once and passed the recorded H-optimus-1 arm through the same protocol. The control returns $\widehat I = 0.007$ nats with a 90 percent interval of 0 to 0.016 against a threshold of 0.019, and a usable recoverability of $-0.001$ nats (AUC 0.50). It is unresolved at every $n$, and its usable curve is flat at zero. An unresolved record indicates insufficient evidence under the evaluated representation, patient budget and protocol. It is not evidence that the molecular information is absent from the tissue, and the same state may be resolved under another projection, a larger cohort or another readout.

\subsection*{A positive global estimate can conceal a context without information}
A cohort mixes contexts such as scanners, sites and histological subtypes, and recoverability measured over the cohort averages over them. A context in which the representation carries nothing can therefore sit inside a positive estimate, much as hidden strata conceal failures of classifiers in medical imaging\cite{oakdenrayner2020hidden}. To show this with a known truth, we simulated two contexts $S\in\{A, B\}$ that the estimator does not observe, with the same distribution of a 50-dimensional representation in both (Methods). In context A the state depends on three coordinates and $I(\bZ;Y\mid S = A) = 0.170$ nats. In context B the state is independent of the representation at the same prevalence, so $I(\bZ;Y\mid S = B) = 0$.

\begin{figure*}
\centering
\includegraphics[width=\textwidth]{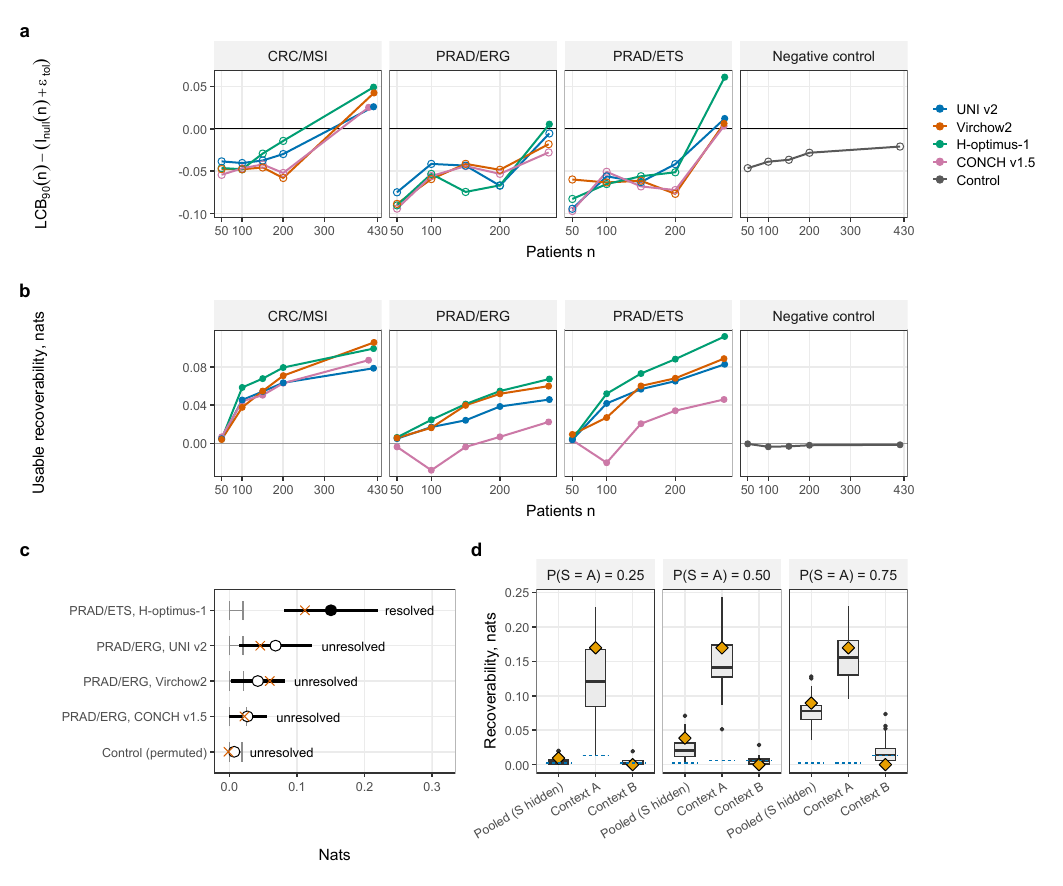}
\caption{\textbf{Evidence sufficiency, unresolved records and a hidden context.}
\textbf{a}, Margin of the lower 90 percent bound of the estimate over the resolution threshold, $\mathrm{LCB}_{90}(n) - \{\bar I_0(n) + \epsilon_{\mathrm{tol}}\}$, against the number of patients $n$ for the twelve recorded arms and the negative control (H-optimus-1 colorectal arm with permuted MSI labels). Points at $n \leq 200$ summarise 50 label-stratified subsamples with the projection refitted; the last point of each line is the full cohort. Filled points, resolved; open points, unresolved; the first filled point is $N_{\mathrm{evidence}}$. \textbf{b}, Usable recoverability under the in-fold ridge readout against $n$, mean over the same subsamples (five-fold cross-fitting within each) and, at the full cohort, mean over ten repeats of five-fold cross-fitting. \textbf{c}, Records at the full cohort for the resolved arm with the largest estimate, the three unresolved arms and the negative control: circle, estimate (filled if resolved); black bar, 90 percent half-sampling interval; grey bar, zero to the permutation null mean plus $\epsilon_{\mathrm{tol}}$; cross, usable recoverability. \textbf{d}, Hidden-context simulation: PathMI on the pooled cohort, on the patients of context A and on those of context B, over 50 cohorts of 400 patients for each fraction $\Pr(S = A)$; box, quartiles and 1.5 interquartile-range whiskers; diamond, true information; dashed line, mean of 50 fits to independent labels at that sample size. Nats.}
\label{fig:evidence}
\end{figure*}

Fig.~\ref{fig:evidence}d reports PathMI over 50 cohorts of 400 patients for three mixing fractions. Here an estimate exceeds its null when it lies above the null mean plus two standard deviations, which is above-null detection and not the composite resolution criterion of \eqref{eq:resolved}. With equal contexts the pooled estimate is 0.023 nats (truth 0.039) and exceeds its null in 88 percent of cohorts. In the same cohorts the estimate is 0.147 nats in context A and 0.006 nats in context B, where it stays within its null band in 98 percent. When context A is three quarters of the cohort the pooled estimate rises to 0.078 nats and exceeds its null in every cohort, while context B still carries nothing. When context A is a quarter of the cohort the pooled estimate exceeds its null in only 18 percent of cohorts, although those patients carry 0.170 nats. Thus a pooled record supports a statement about the cohort as mixed, and a statement about a subgroup requires a record measured within that subgroup.

\subsection*{PathMI has the lowest error when the signal is sparse and the dimension exceeds the sample size}
In a simulation of 72 settings with $n$ from 100 to 500, $p$ from 50 to 500, 5 to 50 true signals and three signal strengths (Methods), PathMI has the lowest root mean squared error of four estimators in 12 of the 15 cells with $p \geq n$ and five true signals, at a median of 0.55 times the error of LASSO-CV (Supplementary Fig.~\ref{fig:rmse_heatmap}). At $n = 100$, $p = 500$ its error is 0.067 against 0.123 for LASSO-CV, with OLS undefined, and in this regime its error is nearly flat in $p$ where LASSO-CV rises with it, the sparsity property of the horseshoe. With 20 or 50 true signals, however, LASSO-CV has the lower error in 24 of the 30 cells with $p \geq n$. In these cells the conservative bias of PathMI grows with the number of signals (mean $-0.04$, $-0.14$ and $-0.22$ nats for 5, 20 and 50). The real-data fits select 1 to 17 coordinates in 191 of the 192 cells and 1 to 13 in the twelve recorded arms (Supplementary Table~\ref{tab:subsampling}), which is the sparse regime. The exception is the unstable CONCH v1.5 configuration noted above, whose walk selects all 50 coordinates at the recorded seed. LASSO-CV settles at a positive bias from over-selection of correlated noise, OLS overfits the likelihood ratio wherever it is defined, and the Donsker-Varadhan bound at a linear critic sits far below the identity (Supplementary Figs.~\ref{fig:mi_scatter} to~\ref{fig:nselected}). PathMI's own bias is conservative and attenuates from $n = 100$ to 500 (by a factor of 1.8 over all cells).

\section*{Discussion}

We have introduced a framework for the operational measurement of molecular recoverability in the embeddings of pathology foundation models and applied it to four models, two cancers and three molecular states. The evaluated representations carry measurable molecular information, up to 30 percent of the label entropy. Measured recoverability depends on the analytical representation. Across the evaluated grid the projection produced substantial variation, whereas most differences between models were smaller than the numerical tolerance once patients were counted as units. Pooling mattered little, recoverability did not follow embedding width, and the order of the models changed with the state. One configuration, H-optimus-1 with cosine kernel PCA and moment pooling, came within 0.004 nats of the best in every state and provides a promising reference within the evaluated cohorts. Nuisance structure has to be measured as part of the recoverability. Specimen size and stage carried a tenth of the colorectal estimate, purity was not selected in the prostate fits, and scanning batch carried a small part of the ERG estimate. The tissue-sampling burden of the fixed linear readout is a measurable property of the pair of model and state, moderately robust to the tile draw and not predictable from the estimate. Measurement complements prediction. A benchmark reports what one classifier achieved. The represented information, with its null and tolerance, reports what the representation carries. The incremental recoverability reports what it adds to the measured covariates, and the usable recoverability reports what a named readout extracts in new patients, with every transformation fitted in the training patients. Under a ridge readout the two track each other ($r = 0.85$), and for the thinly spread ERG fusion signal the model with the largest estimate was not the model with the largest usable recoverability. The Recoverability Record carries these quantities with their provenance, an evidence status and the interpretations the protocol supports, so that a model and a state are compared as measurements. In these cohorts every resolved record met the resolution criterion only at the largest evaluated sample size.

The estimates should be read within their scope. The estimate is a joint quantity over the selected components, not a sum of per-component marginals, and neither the incremental recoverability nor the tile-level specific surprise partitions a total. The difference between the colorectal and prostate results is not pure biology, since the cohorts differ in tissue, prevalence, roster, covariates and provenance; the states are compared on the scale of their entropies, and the cohorts are not compared with each other. The order of the models and its dependence on the state are properties of these models on these states at this magnification, and the interaction we report is the reason transfer to other backbones or cancers cannot be assumed. Covariate-adjusted recoverability does not establish causal attribution or exclude residual confounding by unmeasured biological, clinical or acquisition-related variables. The TCGA slides may also overlap with the pretraining data of some of the foundation models, and patient-held-out readouts do not establish independence from pretraining. The study is a measurement. The usable recoverability is cross-fitted within these cohorts and is not tested on a second one, and the tile maps are drawn from the in-sample fit and show where the fitted readout finds evidence. The assumptions of the estimator (the working prior of the marginal-likelihood walk, the retained dimension and the exactness of the tile decomposition for the linear arm only) are stated in Methods. We varied the first two, and the conclusions hold across the retained dimension and the working prior; half-sampling gives a patient-level interval for every recorded estimate. The unit of analysis is the patient, because a patient's several slides counted as separate observations would double-count evidence in the marginal likelihood, as the bootstrap does. Three records, all for ERG fusion, are unresolved at these cohort sizes, and the learning curves suggest that two of them may be limited by the number of patients and one by the representation. The walk can also be unstable across chains when the evidence is flat over $k$, as it is for one CONCH v1.5 configuration that lies outside the numerical tolerance, and longer or multiple chains per fit would tighten the tolerance. A pooled record describes the cohort as mixed. The simulation shows that a context without information can sit inside a positive pooled estimate, so records conditional on named subgroups, and their transport to a second cohort, are the measurements that would license claims about a subgroup. A measurement qualified in a pooled population does not automatically qualify inference in a constituent subgroup. Likewise, patient-level recoverability does not establish spatially localized molecular fidelity; that question requires independent, spatially matched molecular evidence. What remains is a tile-level instance classifier that would replace the as-if reading by a calibrated conditional probability per tile, and a second cohort on which the usable recoverability measured here could be tested as a prediction.

More broadly, this work motivates a programme in the measurement of molecular information in pathology foundation models. Recoverability, with its null, its tolerance, its usable counterpart and its sampling burden, can be mapped across molecular targets and diseases as models and cohorts accumulate, so that the limits of molecular inference from histology are documented before classifiers are trained against them. Those limits should account for confounding, with each cohort's nuisance structure measured as part of the recoverability, and the tile-level decomposition is a first step toward a spatial and multiscale account in which the evidence for a state is located within the slide, followed across magnifications and related to the structures that pathologists name.

As computational representations are increasingly reused across automated scientific workflows, measurements of recoverability should document their assumptions, context, uncertainty and limits of interpretation. The Recoverability Record provides an initial machine-readable evidence artifact for future investigation of how inferential qualifications propagate across analytical workflows, how complementary representations contribute information, and which additional measurements are required to resolve scientific uncertainty.

\section*{Methods}

\subsection*{Data}
We studied the colorectal (CRC, the merged colon and rectal projects) and prostate (PRAD) adenocarcinoma cohorts of TCGA: H\&E whole slide images scanned at 40X with paired clinical and molecular annotation. The colorectal state is microsatellite instability, MSI-high against the pooled stable and MSI-low classes; the prostate states are ERG fusion and fusion of any ETS family member. Pre-processing and feature extraction were performed once per cohort and model with Trident\cite{zhang2025standardizing}, which segments tissue, removes artefacts including pen markings, cuts tiles at 20X (about 0.5 microns per pixel) at the size each model expects, and extracts tile features without colour normalisation; Trident produced embeddings for 435 colorectal and 450 prostate slides. UNI v2\cite{chen2024uni} takes 256 pixel tiles and returns 1536 features; Virchow2\cite{zimmermann2024virchow2} takes 224 pixel tiles and returns 2560; H-optimus-1\cite{bioptimus2025hoptimus1} takes 224 pixel tiles and returns 1536; CONCH v1.5\cite{lu2024conch, ding2025titan}, the vision tower of a vision-language model, takes 512 pixel tiles and returns 768, so a slide yields about 4.5 times fewer CONCH tiles (median per analysed slide in colorectal cancer 1533 against 6866 for H-optimus-1). A slide entered the analysis if its patient carried a label and the slide had at least 100 tiles under the model in question. The filter is applied per model, so rosters differ: 428 colorectal slides under UNI v2 and H-optimus-1, 429 under Virchow2 and 416 under CONCH v1.5, whose larger tiles push 12 more small specimens under the floor, and 298, 297, 298 and 297 prostate slides. The unit of analysis is the patient. Seven patients in each cohort contribute two to eight slides, whose labels agree, and the slide-level pooled vectors of such a patient are averaged into one patient vector, so the rosters are 408 to 421 colorectal and 271 to 272 prostate patients (693 patients and 727 slides over all rosters). Every fit, permutation, fold and subsample uses patients as units, since tiles or slides of one patient on both sides of a split inflate performance\cite{bussola2021ai}.

\subsection*{Patient-level representation}
Let patient $i$ have $T_i$ tiles with embeddings $\mathbf{z}_{it}\in\R^{D}$. Mean pooling takes $\bar{\mathbf{z}}_i = T_i^{-1}\sum_t \mathbf{z}_{it}$; norm-weighted pooling weights tiles by $\|\mathbf{z}_{it}\|_2$; moment pooling concatenates the mean with the elementwise standard deviation, returning $2D$ coordinates; attention pooling takes $\sum_t a_{it}\mathbf{z}_{it}$ with $a_{it}\propto\exp\{\mathbf{v}^{\top}\tanh(\mathbf{W}^{\top}\mathbf{z}_{it})\}$, where $\mathbf{W}\in\R^{D\times 128}$ and $\mathbf{v}\in\R^{128}$ are drawn once from the Kaiming uniform distribution with seed 42 and never trained. We call this arm untrained random attention. It is a sensitivity arm that uses no label, and it does not test trained attention pooling, whose weights would be fitted to the state. A patient with several slides receives the average of its slide-level pooled vectors. Each pooled matrix is column-standardised and reduced to $q = 50$ coordinates by linear PCA or by kernel PCA on the centred Gram matrix of the cosine kernel, the RBF kernel $\exp\{-\|\tilde{\mathbf{z}}_i-\tilde{\mathbf{z}}_j\|^2/(2\sigma^2)\}$ with $\sigma$ the median pairwise distance, or the polynomial kernel $(\tilde{\mathbf{z}}_i^{\top}\tilde{\mathbf{z}}_j/D + 1)^3$, retaining the 50 leading eigenvectors scaled by the square root of their eigenvalues. Standardising before every kernel prevents the RBF and polynomial kernels from being dominated by the raw activation scale, which differs between models of different width. The retained scores are standardised once more, giving $\bZ\in\R^{n\times 50}$; the condition number $\kappa = \lambda_1/\lambda_{50}$ of the retained spectrum is recorded for every projection.

\subsection*{The PathMI estimator}
Let $\bZ\in\R^{p}$ be the representation and $Y\in\{0,1\}$ the state. Recoverability is $I(\bZ;Y) = H(Y) - H(Y\mid\bZ)$, the information in $\bZ$ about $Y$, which bounds the performance of every classifier of $Y$ built on $\bZ$. Under the logistic model $\log[p(Y=1\mid\mathbf{z})/p(Y=0\mid\mathbf{z})] = \mathbf{z}^{\top}\bbeta$, the difference between the log-likelihood $\ell_1$ of a fitted model and that of the intercept-only model $\ell_0$ estimates $n\,I(\bZ;Y)$, but a fitted likelihood rewards every coordinate added. PathMI replaces the fitted likelihoods by marginal likelihoods and selects the coordinates by a walk that charges each its Occam factor.

\paragraph{Ranking.}
Let $\bX = [\mathbf{1}\mid\bZ]$ with coefficients $\bbeta = (\beta_0,\ldots,\beta_p)^{\top}$. We place the horseshoe prior\cite{carvalho2010horseshoe} $\beta_j\mid\lambda_j,\tau\sim\mathcal{N}(0,\lambda_j^2\tau^2)$, $\lambda_j\sim C^{+}(0,1)$, $\tau\sim C^{+}(0,1)$, whose infinite spike at zero and polynomial tails shrink noise coefficients while leaving large signals nearly unshrunk\cite{polson2010shrink, vanderpas2014horseshoe}. The logistic likelihood is made conditionally Gaussian by P\'{o}lya-Gamma augmentation\cite{polson2013bayesian}: with $\omega_i\mid\bbeta\sim\PG(1,\mathbf{x}_i^{\top}\bbeta)$ and working response $\tilde{y}_i = (y_i - 1/2)/\omega_i$, the full conditional of $\bbeta$ is $\mathcal{N}(\mathbf{V}_\omega\bX^{\top}\bOmega\tilde{\mathbf{y}},\,\mathbf{V}_\omega)$ with $\mathbf{V}_\omega = (\bX^{\top}\bOmega\bX + \bD_{\lambda,\tau}^{-1})^{-1}$, $\bOmega = \mathrm{diag}(\omega_i)$ and $\bD_{\lambda,\tau} = \mathrm{diag}(\lambda_j^2\tau^2)$. The local and global scales are sampled through the inverse-gamma representation of the half-Cauchy\cite{makalic2016simple}, and the coefficient block by a Cholesky solve when $p < 0.8n$ and by the $\mathcal{O}(n^2p)$ sampler of ref.~\citenum{bhattacharya2016fast} otherwise. After $B$ burn-in draws and thinning by $T$, the coordinates are ranked by the absolute posterior median, $R(1) = \argmax_j|\hat\beta_j|$ and so on.

\paragraph{Nested model walk.}
A continuous prior yields a posterior that is nonzero everywhere, so a discrete decision is still needed, and searching $2^p$ configurations is infeasible. Following a step-up principle introduced for Gaussian graphical models\cite{bhadury2023subho}, we consider only the nested sequence $\calM_1\subset\calM_2\subset\cdots\subset\calM_K$, where $\calM_k$ contains the intercept and the $k$ highest-ranked coordinates and $K = \min(p, n-1)$. The intercept-only model $\calM_0$ is the reference of the Bayes factor below. Each model is scored by $\log p(\by\mid\bX_k) + \log p(\calM_k)$, where $p(\calM_k) = \Gamma(a+b)\Gamma(a+k)\Gamma(p+b-k)/\{\Gamma(a)\Gamma(b)\Gamma(a+b+p)\}$ is the Beta-Bernoulli probability of the particular subset $\calM_k$. With $a = b = 1$, as implemented, it equals $1/\{(p+1)\binom{p}{k}\}$; the prior it induces on the model size $k$ is uniform, $1/(p+1)$, and the binomial coefficient penalises the number of subsets of each size. The logistic marginal likelihood is approximated by Laplace's method under a Gaussian working prior $\bbeta_k\sim\mathcal{N}(\mathbf{0}, v_\beta\mathbf{I}_{k+1})$:
\begin{equation}
  \log p(\by\mid\bX_k)
  \;\approx\;
  \ell(\hat{\bbeta}_k)
  - \frac{k+1}{2}\log(2\pi v_\beta)
  - \frac{1}{2v_\beta}\|\hat{\bbeta}_k\|^2
  + \frac{k+1}{2}\log(2\pi)
  - \frac{1}{2}\log|\mathbf{H}_k|,
  \label{eq:laplace_ml}
\end{equation}
where $\hat{\bbeta}_k$ is the maximum a posteriori estimate found by Newton-Raphson, $\ell$ the logistic log-likelihood and $\mathbf{H}_k = \bX_k^{\top}\mathrm{diag}\{\hat{\pi}_i(1-\hat{\pi}_i)\}\bX_k + v_\beta^{-1}\mathbf{I}_{k+1}$ the negative posterior Hessian. The selected size is $k^* = \argmax_{1\leq k\leq K}[\log p(\by\mid\bX_k) + \log p(\calM_k)]$ and the active set $\hat{\mathcal{S}} = \{R(1),\ldots,R(k^*)\}$. The walk maximises over the ranked candidate sizes, so a coordinate can belong to the selected set even when adding it alone to the previous model lowers the score. Within the selected subspace the coefficients receive Gaussian working prior regularization, and the adaptive shrinkage is the role of the horseshoe in the ranking stage. The two stages are a shrinkage ranking followed by an evidence-based decision. They do not form one coherent posterior, and $k^*$ depends on $v_\beta$ through the second and third terms of \eqref{eq:laplace_ml}.

\paragraph{Estimate.}
The estimate is the log Bayes factor of the selected model against the intercept-only model, per observation, floored at zero:
\begin{equation}
  \widehat{I}_{\mathrm{PathMI}}(\bZ;Y)
  = \max\!\left\{
      \frac{\log p(\by\mid\bX_{k^*}) - \log p(\by\mid\mathbf{x}_0)}{n},\;0
    \right\}.
  \label{eq:subho_mi}
\end{equation}
The estimator returns the raw value and the condition number of $\mathbf{H}_{k^*}$, since the floor can mask an unreliable Laplace approximation. Both are recorded for every fit. All real-data fits used 2000 Gibbs iterations, 500 discarded and every tenth draw retained, $v_\beta = 1$, which matches the unit variance of the standardised columns of $\bZ$, and seed 42. The estimator simulation discarded 200 iterations.

PathMI is an operational estimator of molecular recoverability within a specified representation and working model family. Its relationship to population mutual information depends on model specification, prior, dimensionality, sample size and model selection. Although the estimator exhibits conservative bias in several simulation settings, it is not guaranteed to provide a lower bound on population mutual information in finite samples.

\subsection*{Inference protocol}
\paragraph{Permutation null.}
Because the selected model always fits the labels a little, the estimate is not centred at zero under independence. We refit the full estimator, ranking, walk and selection included, on 200 label permutations, report the permutation $p$ value $(1 + \#\{b : \widehat{I}_b \geq \widehat{I}\})/201$, and report the null mean $\bar{I}_0$ and standard deviation $s_0$ beside every estimate.

\paragraph{Selection of the projection.}
Within each combination of cohort, state, model and pooling, the projection with the largest estimate is selected and tested against the maximum-statistic null, the max-T $p$ value being $(1+\#\{b : \max_c \widehat{I}_{b,c}\geq \widehat{I}_{\mathrm{sel}}\})/201$, which controls the familywise error rate over the four candidates; no candidate is excluded on its own $p$ value before the maximum is formed. The 200 label permutations are drawn once for each cohort and model and shared by the four candidates and both prostate states, so that the maximum is taken over a joint permutation; each permuted fit uses its own seed.

\paragraph{Selection of the recorded configuration.}
The Recoverability Record of each model and state uses the largest of the 16 pooling and projection estimates, chosen on the full cohort. We test it against the maximum over all 16 configurations, $p_{\max 16} = (1+\#\{b : T_b\geq T_{\mathrm{obs}}\})/201$ with $T_b = \max_c \widehat{I}_{b,c}$ and $T_{\mathrm{obs}} = \max_c \widehat{I}_c$ over the 16 configurations. The test is valid because the permutations are shared, and we verified their alignment from the stored fits: every configuration holds all 200 permuted fits; the permutation matrix is reconstructed exactly from its seed; and 48 permuted fits (two configurations and two permutations per pair) refitted from the pooled matrices with the reconstructed labels reproduce the stored estimates exactly. $p_{\max 16}$ adjusts detection within each model-state pair. It does not adjust across pairs, and it does not correct the magnitude of the winning estimate. The evidence status of the record (\eqref{eq:resolved}) uses the fixed-arm permutation null of the recorded configuration, so it is a configuration-conditional heuristic, and we report $p_{\max 16}$ beside it.

\paragraph{Incremental recoverability.}
For every selected configuration we fit Model 1 with the covariates only, $\mathbf{C}\to Y$, Model 2 with covariates and embedding, $(\mathbf{C},\bZ)\to Y$, and the embedding-only model, and define the incremental recoverability beyond measured covariates as the gain in \eqref{eq:subho_mi} when $\bZ$ is added to $\mathbf{C}$. It is a model-based difference of two PathMI estimates and is not itself an estimate of the population conditional mutual information. The base covariates are the standardised log tile count, which indexes specimen size and scanned area, and the standardised ordinal AJCC stage (colorectal) or reviewed Gleason sum (prostate); a rectal-site indicator was dropped because no rectal slide survived the roster. For prostate cancer the annotation also records scanning batch and ABSOLUTE tumour purity, and we fitted an extended set with each added singly and together: purity standardised after median imputation (36 of 300 rows lack it), batch as one standardised indicator per batch with at least eight patients, eleven in all, smaller batches pooled and the largest batch as reference. Covariate share is the covariate-only estimate over the combined estimate; synergy is the combined estimate minus the sum of the single-block estimates.

\subsection*{Comparison of foundation models}
The design has three states, four models, four projections and four pooling rules, 192 cells with one estimate and null each, and every comparison is made within matched blocks. Configuration-level summaries describe the evaluated analytical grid. Configurations reuse patients and model-specific rosters differ; the comparisons do not constitute independent biological replications or definitive population-level model rankings. The variance partition is the fraction of the within-state sum of squares explained by each factor's main effect under an additive model. To test whether the model effect depends on the state we fit the fixed-effects linear model with all two-way interactions and used the three- and four-way interactions, on 135 degrees of freedom, as error; this treats each cell's estimate as exact, so the $F$ ratios describe the fitted grid rather than the sampling variability of the estimator. For a factor with four levels, a block is one combination of the other three, and the four estimates in a block are ranked. We summarise the mean ranks over the 48 blocks with the Friedman statistic\cite{friedman1937use} and pairwise differences with Wilcoxon signed-rank statistics\cite{wilcoxon1945individual} with Holm's adjustment\cite{holm1979simple}, and we read all of them as descriptive summaries of the grid; and agreement between the three states on the ordering of the models is Kendall's $W$\cite{kendall1939problem}, which is 1 for identical orderings. A configuration is one of the 64 combinations of model, projection and pooling; its largest shortfall from the state's best estimate across states is read against the numerical tolerance.

\subsection*{Tile-level decomposition}
Under mean pooling with linear PCA the representation is an affine function of the tile embeddings. Write the projection as $\bZ_{i\cdot} = \boldsymbol{\Lambda}^{-1}\{\mathbf{Q}^{\top}\mathbf{D}^{-1}(\bar{\mathbf{z}}_i - \mathbf{c}) - \boldsymbol{\mu}\}$, with $\mathbf{c}$ and $\mathbf{D}$ the column centre and scale of the pooled matrix, $\mathbf{Q}\in\R^{D\times 50}$ the retained rotation and $\boldsymbol{\mu}$, $\boldsymbol{\Lambda}$ the standardisation of the scores, and let $\hat{\bbeta}_{k^*} = (\hat\beta_0,\hat{\bbeta}_{\hat{\mathcal{S}}})$ be the maximum a posteriori coefficients of the selected model. Because the mean is linear,
\begin{equation}
  \hat\eta_i \;=\; a_0 + \frac{1}{T_i}\sum_{t=1}^{T_i} g(\mathbf{z}_{it}),
  \qquad
  g(\mathbf{z}) = \{\mathbf{D}^{-1}(\mathbf{z}-\mathbf{c})\}^{\top}\mathbf{Q}_{\hat{\mathcal{S}}}\boldsymbol{\Lambda}_{\hat{\mathcal{S}}}^{-1}\hat{\bbeta}_{\hat{\mathcal{S}}},
  \qquad
  a_0 = \hat\beta_0 - \boldsymbol{\mu}_{\hat{\mathcal{S}}}^{\top}\boldsymbol{\Lambda}_{\hat{\mathcal{S}}}^{-1}\hat{\bbeta}_{\hat{\mathcal{S}}},
  \label{eq:tile_decomp}
\end{equation}
so every tile contributes a scalar to the logit, which for a patient with several slides is the average over the slides of their tile means, and the identity is checked numerically on every patient. The specific surprise of a tile\cite{deweese1999how} is $\mathrm{SI}_{it} = \mathrm{KL}\{\mathrm{Bern}(\pi_{it})\,\|\,\mathrm{Bern}(\bar p)\}$ with $\pi_{it} = \sigma\{a_0 + g(\mathbf{z}_{it})\}$ and $\bar p$ the prevalence, the logit the model would assign to a slide composed of tiles like $t$; it is non-negative, and its tile average is not the slide's contribution, since it is nonlinear in the logit. Under the true model the expectation of the slide-level surprise over $\bZ$ would be $I(\bZ;Y)$; the tile-level quantity is an as-if reading with no such identity. The Laplace approximation supplies $\bbeta_{k^*}\sim\mathcal{N}(\hat{\bbeta}_{k^*},\mathbf{H}_{k^*}^{-1})$\cite{tierney1986accurate}; 500 draws propagated through the decomposition give per tile the 5 and 95 percent quantiles of $\mathrm{SI}_{it}$, per slide the posterior standard deviation of $\hat\eta_i$, and per patient the plug-in term $\ell_i = \log\hat{p}(y_i\mid\bZ_{i\cdot}) - \log\bar{p}(y_i)$, whose mean is the plug-in estimate with a 90 percent posterior interval; the plug-in estimate uses the fitted likelihood and exceeds \eqref{eq:subho_mi}, and the interval omits selection uncertainty. We call a tile high-surprise when the lower 5 percent quantile of its specific surprise exceeds $\bar{I}_0 + 2 s_0$ for the arm. The threshold was fixed before any map was drawn.

\subsection*{Represented, incremental and usable recoverability}
We separate three quantities for a representation $\bZ$, a state $Y$ and clinicopathologic covariates $\mathbf{C}$. The represented information is $I(\bZ;Y) = H(Y) - H(Y\mid\bZ)$, which PathMI estimates by \eqref{eq:subho_mi}. The population estimand behind the incremental recoverability is the conditional mutual information
\begin{equation}
  I(\bZ;Y\mid\mathbf{C}) \;=\; I(\bZ,\mathbf{C};Y) - I(\mathbf{C};Y),
  \label{eq:attributable}
\end{equation}
the information about $Y$ in $\bZ$ that the covariates do not already carry, by the chain rule for mutual information\cite{cover2006elements}. The incremental recoverability defined above is a model-based empirical counterpart of it. The usable information of a readout family $\mathcal{F}$ is the predictive $\mathcal{F}$-information of Xu et al.\cite{xu2020usable},
\begin{equation}
  I_{\mathcal{F}}(\bZ\to Y) \;=\; H_{\mathcal{F}}(Y) - H_{\mathcal{F}}(Y\mid\bZ),
  \qquad
  H_{\mathcal{F}}(Y\mid\bZ) \;=\; \inf_{f\in\mathcal{F}} \mathrm{E}\{-\log f(Y\mid\bZ)\},
  \label{eq:usable_pop}
\end{equation}
where $H_{\mathcal{F}}(Y)$ is the same infimum over the members of $\mathcal{F}$ that ignore $\bZ$. When $\mathcal{F}$ contains the constant predictors, $H_{\mathcal{F}}(Y) = H(Y)$ and $H_{\mathcal{F}}(Y\mid\bZ)\geq H(Y\mid\bZ)$, so the usable information cannot exceed the represented information. This bound holds for the population quantities, in which the constant predictor uses the true marginal of $Y$. The cross-fitted estimate below uses the prevalence of the training patients and need not respect it. In words, the three quantities measure what the representation carries, what it adds to the measured covariates and what a named readout can take from it in a new patient. Their estimates need not keep the population ordering, because PathMI is conservative at these sample sizes (simulation) and the cross-fitted estimate below refers to readouts fitted on four fifths of the patients.

\subsection*{Usable recoverability}
PathMI measures the information a representation carries about the state in the patients at hand. Whether that information can be extracted in a new patient depends on a readout, so we define, for a readout family $\mathcal{F}$, the cross-fitted usable recoverability
\begin{equation}
  I^{(\mathcal{F})}_{\mathrm{usable}} \;=\; \frac{1}{n}\sum_{i=1}^{n}\log\frac{\hat p_{-i}(y_i\mid\bZ_{i\cdot})}{\hat p_{-i}(y_i)},
  \label{eq:usable}
\end{equation}
where $\hat p_{-i}$ is fitted on the patients outside the fold that contains patient $i$ and $\hat p_{-i}(y)$ is the prevalence in those patients. It is not a second estimator of $I(\bZ;Y)$: it is the out-of-patient log-likelihood gain of a particular readout, which $I(\bZ;Y)$ bounds from above, and it can be negative when the readout overfits. Two families were used. The recorded one is a ridge logistic readout on all 50 coordinates with its penalty chosen by ten-fold inner cross-validation, a shrinkage readout any laboratory could deploy. The second is the PathMI readout itself, the horseshoe ranking, the walk and the maximum a posteriori logistic model on the selected coordinates, all refitted inside the training folds and returning the prevalence when the walk's best model has lower evidence than the null; it shows how far the usable quantity depends on the family. Folds are stratified by label, $K = 5$, and the procedure is repeated over $R = 10$ fold assignments. We report the mean over repeats, its standard deviation and the out-of-patient area under the curve. Every data-dependent transformation is fitted in the training patients of each fold\cite{varma2006bias, kapoor2023leakage}: the column means and scales of the pooled matrix, the principal components or the kernel eigenvectors with the RBF bandwidth and the centring of the Gram matrix, the standardisation of the scores, and the ridge penalty. Held-out patients are projected with the training fit, by the rotation for linear PCA and by the out-of-sample extension of kernel PCA\cite{scholkopf1998kernel}. In the latter, a held-out patient's kernel row against the training patients is centred with the training Gram means and multiplied by the training eigenvectors scaled by the inverse square root of their eigenvalues. Pooling is computed within each slide and estimates nothing across patients. Fitted on all patients, the same code reproduces the stored projections to $2\times10^{-12}$. We computed both readouts for all 192 cells and, in the same folds and with the same seeds, the ridge readout on a projection fitted once on all patients, so that the two are paired. The PathMI readout fitted on all patients gives the in-sample plug-in log-likelihood ratio, which exceeds \eqref{eq:subho_mi} because it charges no Occam factor.

\subsection*{Robustness of the estimator}
Three assumptions of the estimator were varied on eight configurations: the best configuration of each state (Virchow2 with linear PCA and mean pooling for MSI, H-optimus-1 with cosine kernel PCA and moment pooling for ERG and ETS fusion) and five chosen to be difficult, namely the narrowest model with the polynomial kernel (CONCH v1.5, polynomial kernel, moment pooling, MSI), a lower-ranked model on the hardest state (Virchow2, cosine, moment, ERG fusion), the configuration nearest the permutation floor (CONCH v1.5, polynomial, moment, ERG fusion), the tile-level readout arm (H-optimus-1, linear PCA, mean pooling, MSI) and the linear arm of the leading model on the hardest state (H-optimus-1, linear PCA, moment pooling, ERG fusion). The retained dimension was swept over $d\in\{10,20,30,50,75,100\}$ by rebuilding the projection from the pooled matrices with the pipeline's code, which at $d = 50$ reproduces the stored matrices to machine precision; the working prior variance over $v_\beta\in\{0.1,0.3,1,3,10,30,100\}$; and the horseshoe chain over five seeds, with the basic-binomial model-size prior in place of the beta-binomial. At every dimension and prior value the estimator was refitted on 100 label permutations, so that the estimate is read against the null floor of that setting. Sampling uncertainty over patients was measured by subsampling without replacement\cite{politis1999subsampling}. For the 48 selected arms and the twelve linear-PCA mean-pooling arms, the full estimator was refitted on $B = 200$ random halves of the patients. The standard error at $n$ is the delete-$d$ jackknife estimate with $d = n - m$\cite{shao1989jackknife}, $\mathrm{s.e.}_n = \mathrm{s.d.}_m\{m/(n-m)\}^{1/2}$, which for $m = n/2$ equals the standard deviation of the half-sample estimates. The 90 percent interval is the estimate $\pm 1.645$ standard errors, truncated at zero. The bootstrap with replacement is not appropriate for this estimator: a resample duplicates about 37 percent of the patients, a duplicated patient enters the marginal likelihood twice while the Occam penalty grows only with $\log n$, and the walk admits more coordinates, so the resampled estimates sat a median of 0.045 nats above the point estimates over the 57 arms, from $-0.006$ to $+0.075$ (Supplementary Table~\ref{tab:subsampling}). Because the same seed draws the same patients, a contrast between two arms on the same roster is paired through the draws; contrasts across rosters use the root sum of squares, which is conservative.

\subsection*{Numerical tolerance and measurement units}
Every contrast $\Delta I$ in the Results is reported in two units. The first is $\Delta I/\epsilon_{\mathrm{tol}}$, with $\epsilon_{\mathrm{tol}}$ the empirical numerical tolerance of the protocol: the largest discrepancy, within a model group, between the original fit and two refits that should return the same estimate. These are a replicate refit with an independent random-number stream (48 selected arms) and a refit after the projection is recomputed by an independent routine (192 cells). The tolerance includes the Monte Carlo error of the sampler\cite{flegal2008markov}. It is 0.0163 nats over the vision-only models (the largest discrepancy per model is 0.0112 nats for UNI v2 and Virchow2 and 0.0163 for H-optimus-1) and 0.0215 nats for CONCH v1.5. The tolerance is empirical and protocol-specific. It is not a universal error bound, and it does not cover arms that are unstable across chain seeds, which we flag separately (one CONCH v1.5 configuration, 0.032 to 0.104 nats over five seeds). The null covariate block, in which a covariate set carrying no information is added to the model, checks the sensitivity to model specification and is reported separately (a change of 0.012 nats in 1 of 32 arms). The second unit is $\Delta I/\mathrm{s.e.}$, the contrast relative to its half-sampling standard error, which asks whether the cohort could have produced it. A contrast below one tolerance unit is reported as unresolved whatever its standard-error ratio. Using a separate tolerance for each model, instead of each model group, leaves every evidence status unchanged.

\subsection*{Tissue-sampling burden}
For every model and state the burden is measured under the model's linear readout, mean pooling with linear PCA, in which the logit computed from $m$ tiles per slide is the affine map \eqref{eq:tile_decomp} applied to the mean of those $m$ tile embeddings. Holding the fitted model fixed, each slide's logit is recomputed from $m$ tiles drawn at random without replacement (all tiles when the slide has fewer), for $m$ on a 16-point grid from 5 to 2500 and $R = 20$ draws, and the plug-in estimate $I_m$, the in-sample log-score gain of the fixed readout, is formed over patients. The burden at level $q$, the number of tiles needed to retain a fraction $q$ of the fixed linear readout's whole-slide in-sample plug-in log-score gain, is
\begin{equation}
  N_q(Y, M) \;=\; \min\{m : I_m / I_{\mathrm{full}} \geq q\},
  \label{eq:burden}
\end{equation}
reported for $q = 0.90$ and $0.95$ in tiles and, since tile size differs between models (224, 256 and 512 pixels at 20X, about 0.5 microns per pixel), in square millimetres of tissue. $N_q$ is computed from the mean curve over draws. Its robustness to the tile draw is measured by resampling the 20 draws with replacement 2,000 times and recomputing the mean curve and $N_q$ in each resample, which gives a 90 percent interval for every $N_q$, Kendall's $W$ of the ranks of the twelve (model, state) pairs across resamples, and the probability of every pairwise order. The burden is that of applying a model fitted once on whole-slide means, and the linear arm is not necessarily the recorded configuration of the model.

\subsection*{Patient-number learning curves and evidence status}
For each recorded arm and the negative control we drew $B = 50$ subsamples of $n$ of the $N$ patients without replacement, for $n\in\{50, 100, 150, 200\}$ and $n = \lfloor N/2\rfloor$ (204 to 210 in colorectal and 135 or 136 in prostate cancer), and the full cohort completes the grid. Each subsample is stratified by label so that it keeps the cohort prevalence, and the same seed draws the same patients for arms on the same roster. Each subsample is analysed as a study of its own. The projection is refitted on the $n$ patients and retains $\min(50, r)$ components, with $r$ the numerical rank. PathMI is fitted, PathMI is refitted once on permuted labels, and the usable recoverability is cross-fitted with five folds and the in-fold transformations above. Subsamples of one cohort share patients, so the spread of the $B$ estimates understates the variability of a study of $n$ independent patients by the finite-population factor $1 - n/N$. We therefore take $\mathrm{s.e.}(n) = \mathrm{s.d.}_B(n)/(1 - n/N)^{1/2}$ as the standard error of a study of $n$ patients. At $n = N/2$ this factor is $2^{1/2}$, whereas the delete-$d$ jackknife factor $\{m/(N-m)\}^{1/2}$ of the full-cohort standard error is 1\cite{shao1989jackknife}; the two describe studies of $N/2$ and of $N$ patients. Both scalings are approximate for this adaptive estimator. With $\bar I(n)$ the mean subsample estimate and $\bar I_0(n)$ the mean of the permuted-label refits of the same arm (a fixed-arm null), the measurement is resolved at $n$ when
\begin{equation}
  \mathrm{LCB}_{90}(n) \;=\; \bar I(n) - 1.645\,\mathrm{s.e.}(n) \;>\; \bar I_0(n) + \epsilon_{\mathrm{tol}},
  \label{eq:resolved}
\end{equation}
and $N_{\mathrm{evidence}}$ is the smallest evaluated sample size satisfying this criterion. This criterion provides an operational classification of evidence sufficiency under the evaluated protocol; it is not a formally calibrated confidence procedure for population mutual information. At $n = N$ the recorded estimate, its 200-permutation null mean and its half-sampling standard error are used, and an arm resolved at no $n$ is reported as not resolved at the available $n$. The status of a record is \eqref{eq:resolved} at $n = N$. The finite-population correction is exact for a sample mean. For this estimator it is an approximation, since the spread of the estimate does not scale as $n^{-1/2}$ at these sizes (the walk admits more coordinates as $n$ grows), and $N_{\mathrm{evidence}}$ is read on a grid of six sizes. The negative control is the recorded H-optimus-1 colorectal arm with its MSI labels permuted once (seed 20261119), analysed with the same protocol, including the in-fold usable readout.

\subsection*{Hidden-context simulation}
The simulation asks whether a positive pooled estimate can coexist with a subgroup in which the representation carries no information. We generate a context $S\in\{A, B\}$ with $\Pr(S = A) = \pi_A$, which the estimator does not observe, and $\bZ\sim\mathcal{N}_{50}(\mathbf{0},\boldsymbol{\Sigma})$ with $\Sigma_{jk} = 0.3^{|j-k|}$ in both contexts, so that the context leaves no trace in the representation. In context A, $\mathrm{logit}\Pr(Y = 1\mid\bZ) = -0.8 + 1.4Z_1 - 1.1Z_2 + 0.8Z_3$. In context B, $Y$ is independent of $\bZ$ and $\Pr(Y = 1)$ equals the prevalence in context A (0.366), so the label entropy is the same in both contexts. Because $\bZ$ is independent of $S$, the chain rule gives $I(\bZ;Y)\leq I(\bZ;Y,S) = I(\bZ;Y\mid S) = \pi_A\, I(\bZ;Y\mid S = A)$\cite{cover2006elements}, so the pooled information is at most the context-weighted information. We computed the true values by Monte Carlo over $10^6$ draws: $I(\bZ;Y\mid S = A) = 0.170$ nats, and the pooled $I(\bZ;Y)$ is 0.010, 0.039 and 0.089 nats for $\pi_A = 0.25$, 0.5 and 0.75. For each $\pi_A$ we generate 50 cohorts of 400 patients, with $n_A = 400\pi_A$, and fit PathMI to the pooled cohort, to the A patients and to the B patients with the settings of the main analysis. The null at each sample size is the mean of 50 fits to labels drawn independently of $\bZ$, and an estimate exceeds its null when it lies above the null mean plus two standard deviations. This is above-null detection and differs from the composite resolution criterion \eqref{eq:resolved}, which the simulation does not apply.

\subsection*{Recoverability Record}
Each (model, state) measurement is summarised as a record with provenance fields, the model and its Trident feature key, the tile geometry at 20X, the embedding width, the projection and pooling of the recorded configuration (the model's largest estimate over its 16 configurations) and the covariate set, and the measured quantities $n$, $H(Y)$, $\widehat I$, $\widehat I/H(Y)$, the fixed-arm permutation null $I_{\mathrm{null}}$ (mean and s.d.), the joint-permutation $p_{\max 16}$ over the 16 configurations, $\epsilon_{\mathrm{tol}}$, the half-sampling 90 percent interval, the incremental recoverability $I_{\mathrm{adj}}$ beyond the covariates, the in-fold usable recoverability $I_{\mathrm{usable}}$ under the ridge readout with its out-of-patient AUC, $N_{90}$ and $N_{95}$ under the model's fixed linear readout, and the evidence status with $N_{\mathrm{evidence}}$ by \eqref{eq:resolved}. The negative control is recorded in the same form. Each record is also written as a JSON document with fields for provenance, protocol, measurement and evidence (including the learning curve), so that records can be compared and accumulated across models and cohorts by software. Each record additionally specifies the scientific interpretations supported by the evaluated protocol and those not established by the available evidence.

\subsection*{Competing estimators and simulation}
We compared PathMI with three estimators (Supplementary Table~\ref{tab:estimator_summary}). LASSO-CV is $\ell_1$-penalised logistic regression\cite{tibshirani1996lasso, friedman2010glmnet} with $\lambda$ chosen by ten-fold cross-validation, the nonzero coefficients defining the active set and the estimate being the fitted log-likelihood ratio; OLS is a Gaussian linear probability model on all $p$ predictors with $\widehat{I} = \tfrac{1}{2}\log(\hat\sigma^2_0/\hat\sigma^2_1)$, defined only for $p < n$; and DOE Linear evaluates the Donsker-Varadhan bound\cite{donsker1975asymptotic, belghazi2018mine, poole2019variational} at the richest linear critic, $T(\mathbf{z},y) = \mathbf{a}^{\top}\mathbf{z} + \alpha y + y\,\mathbf{w}^{\top}\mathbf{z} + b$, fitted by ridge logistic regression to discriminate joint from permuted pairs with five-fold cross-fitting and the penalty chosen to maximise the cross-fitted bound; a critic additive in $\mathbf{z}$ and $y$ cannot return a positive estimate, and the exact log-ratio contains a softplus term no linear critic represents, so the bound is loose by construction. In simulation we generated $\mathbf{Z}_i\sim\mathcal{N}(\mathbf{0},\boldsymbol{\Sigma})$ with $\Sigma_{jk} = 0.3$ for $j\neq k$ and $\text{logit}\,\Pr(Y=1\mid\mathbf{Z}_i) = \mathbf{Z}_i^{\top}\boldsymbol{\beta}$ with the first $s$ coefficients nonzero, computed the true information by Monte Carlo over 50,000 draws, and crossed $n\in\{100,200,500\}$, $p\in\{50,200,500\}$, $s\in\{5,20,50\}$ and signal strength $\beta\in\{0.3,0.7,1.5\}$, omitting $s\geq p$, giving 72 cells run for 50 replicates each; true information ranges from 0.025 to 0.562 nats. Performance is summarised by bias, root mean squared error, the ratio of estimated to true information, and the true and false positive rates of selection.

\subsection*{Computation}
Every run used R 4.4.3 on a Windows 11 workstation with 28 logical cores and 32 GB of memory. The 192-cell grid at patient level, 38,592 fits with 200 shared permutations per cell, took 3.8 hours on 24 parallel workers. Downstream, the usable recoverability took 59 minutes, half-sampling 41 minutes, the working-prior, chain-seed and bootstrap analyses 1.7 hours and the dimension sweep 55 minutes, each on 24 workers; the tile-level decomposition took 36 and 43 minutes, the learning curves 25 minutes on 22 workers, and the hidden-context simulation 7 minutes on 8 workers.

\subsection*{Reporting summary}
Further information on research design is available in the Nature Portfolio Reporting Summary linked to this article.

\section*{Data availability}
The whole slide images and molecular annotation of the TCGA colorectal (COAD, READ) and prostate (PRAD) cohorts are available from the Genomic Data Commons (\url{https://portal.gdc.cancer.gov}). The tile embeddings were extracted with Trident\cite{zhang2025standardizing} from the public UNI v2, Virchow2, H-optimus-1 and CONCH v1.5 model weights. The 192-cell recoverability grid, the selected-kernel and incremental tables, the tile-level scores, the learning curves and the simulation results that underlie every figure are deposited with the code, together with the thirteen Recoverability Records (twelve measurements and the negative control) as JSON documents.

\section*{Code availability}
PathMI and every script used in this study, including the pipeline, the simulation, the tile-level decomposition and the figure code, are available at \url{https://github.com/sagnikbhadury/PathMI}.

\section*{Acknowledgements}
The results shown here are in part based upon data generated by the TCGA Research Network (\url{https://www.cancer.gov/tcga}).

\section*{Author contributions}
S.B. conceived the estimator and the measurement protocol, wrote the code, ran the analyses and wrote the manuscript. R.K. extracted the embeddings and curated the cohorts. A.R. supervised the study. All authors edited the manuscript.

\section*{Competing interests}
The authors declare no competing interests.

\bibliographystyle{naturemag}
\bibliography{references.bib}

\clearpage
\section*{Supplementary Information}
\setcounter{table}{0}\renewcommand{\thetable}{\arabic{table}}\renewcommand{\tablename}{Supplementary Table}
\setcounter{figure}{0}\renewcommand{\thefigure}{\arabic{figure}}\renewcommand{\figurename}{Supplementary Fig.}
\renewcommand{\theHfigure}{S\arabic{figure}}\renewcommand{\theHtable}{S\arabic{table}}\renewcommand{\theHequation}{S\arabic{equation}}

\subsection*{Supplementary tables}
\begin{table}[htbp]
\centering
\caption{Pairwise comparison of the four foundation models over the 48 matched blocks (task by decomposition by pooling), a descriptive summary of the evaluated grid; the blocks reuse patients and are not independent replications. Count, blocks in which the first model's estimate exceeds the second's; median difference, first minus second, in nats; $p$, Wilcoxon signed-rank test with Holm adjustment over the six comparisons.}
\label{tab:pairwise}
\begin{tabular}{llccc}
\toprule
First & Second & First higher (of 48) & Median difference & Holm $p$ \\
\midrule
H-optimus-1 & UNI v2 & 34 & $+$0.014 & 0.02 \\
H-optimus-1 & Virchow2 & 31 & $+$0.009 & 0.01 \\
UNI v2 & Virchow2 & 26 & $+$0.006 & 0.31 \\
H-optimus-1 & CONCH v1.5 & 39 & $+$0.022 & $<0.0001$ \\
UNI v2 & CONCH v1.5 & 39 & $+$0.014 & $<0.0001$ \\
Virchow2 & CONCH v1.5 & 28 & $+$0.005 & 0.03 \\
\bottomrule
\end{tabular}

\end{table}
\begin{table}[htbp]
\centering
\caption{Spectral conditioning of the selected projections: mean condition number $\kappa$ of the retained spectrum over the four selected kernels per task and model, and the Pearson correlation between the selected estimate and $\kappa$ across the 16 selected cells of each task and across the 12 cells of the three vision-only models.}
\label{tab:cond}
\footnotesize
\setlength{\tabcolsep}{4pt}
\begin{tabular}{lcccccc}
\toprule
 & \multicolumn{4}{c}{Mean $\kappa$ of selected kernels} & \multicolumn{2}{c}{$r(\mathrm{MI},\kappa)$} \\
\cmidrule(lr){2-5}\cmidrule(lr){6-7}
Task & UNI v2 & Virchow2 & H-optimus-1 & CONCH v1.5 & Four models & Without CONCH \\
\midrule
CRC/MSI & 84 & 138 & 54 & 168 & $-$0.18 & $+$0.20 \\
PRAD/ERG & 56 & 72 & 86 & 276 & $-$0.37 & $-$0.27 \\
PRAD/ETS & 62 & 76 & 61 & 220 & $+$0.04 & $-$0.07 \\
\bottomrule
\end{tabular}

\end{table}
\begin{table}[htbp]
\centering
\caption{Percent of variance in estimated mutual information explained by each design factor under an additive model, within task across the 64 grid cells of the four models; the residual contains all interactions.}
\label{tab:var}
\begin{tabular}{lcccc}
\toprule
Task & Foundation model & Decomposition & Pooling & Residual \\
\midrule
CRC/MSI & 30.9 & 31.5 & 0.9 & 36.7 \\
PRAD/ERG & 22.6 & 24.8 & 5.6 & 47.0 \\
PRAD/ETS & 7.0 & 37.4 & 12.5 & 43.1 \\
\bottomrule
\end{tabular}

\end{table}
\begin{table}[t]
\centering
\caption{Incremental mutual information decomposition, CRC/MSI, on selected kernels. Share, covariate-only as a percentage of combined; synergy, combined minus the sum of the single-block estimates. Nats.}
\label{tab:inc}
\footnotesize
\setlength{\tabcolsep}{3.5pt}
\begin{tabular}{llcccccc}
\toprule
Model & Pooling & Covariate & Embedding & Combined & Incremental & Share (\%) & Synergy \\
\midrule
UNI v2 & mean & 0.0120 & 0.0868 & 0.1063 & 0.0943 & 11 & $+$0.0074 \\
UNI v2 & norm & 0.0120 & 0.0938 & 0.1207 & 0.1087 & 10 & $+$0.0150 \\
UNI v2 & moment & 0.0120 & 0.0993 & 0.1101 & 0.0981 & 11 & $-$0.0013 \\
UNI v2 & attention & 0.0120 & 0.1018 & 0.1142 & 0.1022 & 11 & $+$0.0004 \\
Virchow2 & mean & 0.0122 & 0.1184 & 0.1284 & 0.1162 & 10 & $-$0.0021 \\
Virchow2 & norm & 0.0122 & 0.1180 & 0.1176 & 0.1054 & 10 & $-$0.0126 \\
Virchow2 & moment & 0.0122 & 0.1170 & 0.1189 & 0.1067 & 10 & $-$0.0103 \\
Virchow2 & attention & 0.0122 & 0.1159 & 0.1232 & 0.1110 & 10 & $-$0.0049 \\
H-optimus-1 & mean & 0.0120 & 0.1178 & 0.1212 & 0.1092 & 10 & $-$0.0086 \\
H-optimus-1 & norm & 0.0120 & 0.1159 & 0.1261 & 0.1141 & 10 & $-$0.0018 \\
H-optimus-1 & moment & 0.0120 & 0.1163 & 0.1354 & 0.1233 & 9 & $+$0.0070 \\
H-optimus-1 & attention & 0.0120 & 0.1134 & 0.1208 & 0.1087 & 10 & $-$0.0047 \\
CONCH v1.5 & mean & 0.0173 & 0.0944 & 0.0999 & 0.0826 & 17 & $-$0.0118 \\
CONCH v1.5 & norm & 0.0173 & 0.0944 & 0.1109 & 0.0936 & 16 & $-$0.0009 \\
CONCH v1.5 & moment & 0.0173 & 0.0907 & 0.0910 & 0.0737 & 19 & $-$0.0170 \\
CONCH v1.5 & attention & 0.0173 & 0.0921 & 0.1127 & 0.0953 & 15 & $+$0.0032 \\
\bottomrule
\end{tabular}

\end{table}
\begin{table}[htbp]
\centering
\caption{Incremental recoverability in prostate cancer with the extended covariate set. Covariate-only estimates (Model 1) for the base set (log tile count and reviewed Gleason sum), the base set with ABSOLUTE purity, with scanning batch, and with both; and, for the full set, the embedding-only estimate, the combined estimate (Model 2) and the incremental recoverability, each averaged over the four selected pooling arms of the model. Share, covariate-only as a percentage of the combined estimate. Nats.}
\label{tab:prad_cov}
\footnotesize
\setlength{\tabcolsep}{2.5pt}
\begin{tabular}{llcccccccc}
\toprule
State & Model & Base & + purity & + batch & + both & Embedding & Combined & Incremental & Share (\%) \\
\midrule
ERG & UNI v2 & 0 & 0 & 0.0021 & 0.0021 & 0.0519 & 0.0468 & 0.0447 & 4 \\
 & Virchow2 & 0 & 0 & 0.0019 & 0.0019 & 0.0243 & 0.0212 & 0.0193 & 9 \\
 & H-optimus-1 & 0 & 0 & 0.0021 & 0.0021 & 0.0586 & 0.0556 & 0.0536 & 4 \\
 & CONCH v1.5 & 0 & 0 & 0.0023 & 0.0023 & 0.0253 & 0.0253 & 0.0230 & 9 \\
\midrule
ETS & UNI v2 & 0 & 0 & 0 & 0 & 0.0812 & 0.0743 & 0.0743 & 0 \\
 & Virchow2 & 0 & 0 & 0 & 0 & 0.0739 & 0.0739 & 0.0739 & 0 \\
 & H-optimus-1 & 0 & 0 & 0 & 0 & 0.0877 & 0.0877 & 0.0877 & 0 \\
 & CONCH v1.5 & 0 & 0 & 0 & 0 & 0.0691 & 0.0691 & 0.0691 & 0 \\
\bottomrule
\end{tabular}

\end{table}
\begin{table}[t]
\small
\centering
\caption{Properties of the four estimators. Selection, whether variables are selected before the estimate; valid at $p \geq n$, numerical stability in the overparameterised regime; bias direction, the dominant pattern in simulation.}
\label{tab:estimator_summary}
\footnotesize
\setlength{\tabcolsep}{2.5pt}
\begin{tabular}{lllll}
\toprule
Estimator & Selection & Valid at $p\geq n$ & Likelihood & Bias \\
\midrule
PathMI  & Marginal likelihood walk & Yes & Logistic, PG-augmented & Negative (conservative) \\
LASSO-CV  & $\ell_1$ penalty         & Yes & Logistic               & Positive, over-selects \\
OLS        & None                     & No  & Gaussian (LPM)         & Positive, all predictors \\
DOE Linear & None                     & Yes & DV bound, linear critic & Negative, bound loose \\
\bottomrule
\end{tabular}
\end{table}
\begin{table}[htbp]
\centering
\caption{Every major contrast in measurement units: $\Delta I$ in nats, $\Delta I/\epsilon_{\mathrm{tol}}$ with the numerical tolerance $\epsilon_{\mathrm{tol}} = 0.0163$ nats (0.0215 for contrasts involving CONCH v1.5; Methods), and, where a half-sampling standard error applies (delete-$d$ jackknife, Methods), the s.e. and $\Delta I/\mathrm{s.e.}$. A contrast below one tolerance unit is unresolved whatever its s.e. ratio. Tier and factor contrasts are median paired differences over the 48 matched blocks; within-state contrasts are medians over the 16 matched cells or differences of best arms with the half-sampling s.e. (paired where the rosters are identical).}
\label{tab:resolution}
\scriptsize
\setlength{\tabcolsep}{3pt}
\resizebox{\textwidth}{!}{%
\begin{tabular}{llcccc}
\toprule
Group & Comparison & $\Delta I$ & $\Delta I/\epsilon_{\mathrm{tol}}$ & s.e. & $\Delta I/\mathrm{s.e.}$ \\
\midrule
Model tiers (48 blocks) & H-optimus-1 minus UNI v2 & +0.0139 & +0.9 &  &  \\
 & H-optimus-1 minus Virchow2 & +0.0090 & +0.6 &  &  \\
 & UNI v2 minus Virchow2 & +0.0055 & +0.3 &  &  \\
 & H-optimus-1 minus CONCH v1.5 & +0.0222 & +1.0 &  &  \\
 & UNI v2 minus CONCH v1.5 & +0.0139 & +0.6 &  &  \\
 & Virchow2 minus CONCH v1.5 & +0.0053 & +0.2 &  &  \\
Within-state winner (16 cells) & CRC/MSI: H-optimus-1 minus UNI v2 & +0.0185 & +1.1 &  &  \\
Within-state winner (best arms) & CRC/MSI: best H-optimus-1 arm minus best UNI v2 arm & +0.0160 & +1.0 & 0.046 & +0.3 \\
Within-state winner (16 cells) & PRAD/ERG: H-optimus-1 minus UNI v2 & +0.0022 & +0.1 &  &  \\
Within-state winner (best arms) & PRAD/ERG: best H-optimus-1 arm minus best UNI v2 arm & +0.0158 & +1.0 & 0.043 & +0.4 \\
Within-state winner (16 cells) & PRAD/ETS: H-optimus-1 minus UNI v2 & +0.0120 & +0.7 &  &  \\
Within-state winner (best arms) & PRAD/ETS: best H-optimus-1 arm minus best UNI v2 arm & +0.0617 & +3.8 & 0.049 & +1.3 \\
Projection (48 blocks) & cosine minus linear & +0.0118 & +0.7 &  &  \\
 & cosine minus rbf & +0.0137 & +0.8 &  &  \\
 & cosine minus poly & +0.0321 & +2.0 &  &  \\
 & linear minus poly & +0.0190 & +1.2 &  &  \\
Pooling (48 blocks) & moment minus mean pooling & +0.0039 & +0.2 &  &  \\
 & norm minus mean pooling & -0.0000 & -0.0 &  &  \\
 & attention minus mean pooling & -0.0023 & -0.1 &  &  \\
Default configuration & H-optimus-1, linear, moment pooling: worst-case cost & +0.0557 & +3.4 &  &  \\
 & H-optimus-1, cosine, moment pooling: worst-case cost & +0.0035 & +0.2 &  &  \\
Covariates & CRC/MSI: covariate-only (size and stage) & +0.0121 & +0.7 &  &  \\
 & PRAD/ERG: batch-only covariate block & +0.0021 & +0.1 &  &  \\
 & PRAD/ETS: batch-only covariate block & +0.0000 & +0.0 &  &  \\
Selection & max-T selection inflation (about one null s.d.) & +0.0039 & +0.2 &  &  \\
Signal over null & CRC/MSI: largest estimate minus its null mean & +0.1157 & +7.1 &  &  \\
 & PRAD/ERG: largest estimate minus its null mean & +0.0805 & +4.9 &  &  \\
 & PRAD/ETS: largest estimate minus its null mean & +0.1464 & +9.0 &  &  \\
Present minus usable & CRC/MSI: best arm, PathMI minus usable & +0.0128 & +0.8 & 0.010 & +1.3 \\
 & PRAD/ERG: best arm, PathMI minus usable & +0.0169 & +1.0 & 0.014 & +1.2 \\
 & PRAD/ETS: best arm, PathMI minus usable & +0.0385 & +2.4 & 0.007 & +5.3 \\
Sampling uncertainty & CRC/MSI: half-sampling s.e. of the best arm & +0.0346 & +2.1 &  &  \\
 & PRAD/ERG: half-sampling s.e. of the best arm & +0.0357 & +2.2 &  &  \\
 & PRAD/ETS: half-sampling s.e. of the best arm & +0.0421 & +2.6 &  &  \\
\bottomrule
\end{tabular}
}
\end{table}
\begin{table}[htbp]
\centering
\caption{Usable recoverability by state and model: means over the 16 cells of each model and state of the PathMI estimate, the in-sample plug-in log-likelihood ratio of the PathMI readout, and the cross-fitted usable recoverability with its out-of-patient AUC under the ridge readout and under the PathMI readout; last column, cells in which the PathMI-readout value is negative. The ridge values refit the standardisation, projection and penalty in each training fold. The PathMI-readout values are also computed in-fold. Nats.}
\label{tab:usable}
\footnotesize
\setlength{\tabcolsep}{4pt}
\resizebox{\textwidth}{!}{\begin{tabular}{llccccccc}
\toprule
 & & & & \multicolumn{2}{c}{Ridge readout} & \multicolumn{3}{c}{PathMI readout} \\
\cmidrule(lr){5-6}\cmidrule(lr){7-9}
State & Model & $\widehat I$ & In-sample & $I_{\mathrm{usable}}$ & AUC & $I_{\mathrm{usable}}$ & AUC & Negative (of 16) \\
\midrule
CRC/MSI & UNI v2 & 0.083 & 0.119 & 0.076 & 0.82 & 0.044 & 0.75 & 0 \\
 & Virchow2 & 0.093 & 0.151 & 0.092 & 0.84 & 0.033 & 0.75 & 0 \\
 & H-optimus-1 & 0.104 & 0.147 & 0.099 & 0.86 & 0.077 & 0.82 & 0 \\
 & CONCH v1.5 & 0.067 & 0.112 & 0.081 & 0.82 & 0.032 & 0.73 & 0 \\
PRAD/ERG & UNI v2 & 0.031 & 0.045 & 0.020 & 0.61 & 0.008 & 0.58 & 4 \\
 & Virchow2 & 0.014 & 0.023 & 0.035 & 0.65 & $-$0.003 & 0.55 & 11 \\
 & H-optimus-1 & 0.033 & 0.044 & 0.028 & 0.62 & 0.014 & 0.60 & 3 \\
 & CONCH v1.5 & 0.017 & 0.026 & 0.018 & 0.62 & 0.004 & 0.57 & 5 \\
PRAD/ETS & UNI v2 & 0.054 & 0.078 & 0.055 & 0.68 & 0.014 & 0.60 & 6 \\
 & Virchow2 & 0.051 & 0.074 & 0.062 & 0.69 & 0.008 & 0.60 & 3 \\
 & H-optimus-1 & 0.059 & 0.075 & 0.066 & 0.70 & 0.031 & 0.64 & 0 \\
 & CONCH v1.5 & 0.040 & 0.056 & 0.039 & 0.67 & 0.015 & 0.62 & 0 \\
\bottomrule
\end{tabular}
}
\end{table}
\begin{table}[htbp]
\centering
\caption{Retained-dimension sweep for the three primary (top) and five difficult configurations: estimate ($k^*$; permutation null mean over 100 permutations; condition number $\kappa$ of the retained spectrum) at each $d$. The $d = 50$ column reproduces the main-text estimates exactly. Nats.}
\label{tab:dimension}
\scriptsize
\setlength{\tabcolsep}{2pt}
\resizebox{\textwidth}{!}{\begin{tabular}{lcccccc}
\toprule
Configuration & $d = 10$ & $d = 20$ & $d = 30$ & $d = 50$ & $d = 75$ & $d = 100$ \\
\midrule
CRC/MSI, Virchow2, pca mean & 0.024 (4; 0.0010; 14) & 0.072 (10; 0.0015; 38) & 0.081 (11; 0.0023; 62) & 0.118 (11; 0.0032; 137) & 0.122 (12; 0.0038; 278) & 0.122 (12; 0.0043; 465) \\
PRAD/ERG, H-optimus-1, cosine moment & 0.000 (1; 0.0009; 9) & 0.053 (1; 0.0018; 21) & 0.053 (1; 0.0029; 35) & 0.084 (2; 0.0045; 66) & 0.084 (2; 0.0054; 104) & 0.084 (2; 0.0075; 143) \\
PRAD/ETS, H-optimus-1, cosine moment & 0.007 (1; 0.0014; 9) & 0.096 (4; 0.0020; 21) & 0.117 (5; 0.0030; 35) & 0.150 (6; 0.0044; 66) & 0.150 (6; 0.0057; 104) & 0.158 (6; 0.0064; 143) \\
\addlinespace[2pt]
CRC/MSI, CONCH v1.5, poly moment & 0.023 (10; 0.0011; 6) & 0.021 (20; 0.0019; 11) & 0.062 (7; 0.0023; 17) & 0.032 (50; 0.0026; 29) & 0.076 (8; 0.0034; 42) & 0.079 (7; 0.0040; 57) \\
PRAD/ERG, Virchow2, cosine moment & 0.017 (1; 0.0011; 7) & 0.042 (2; 0.0020; 17) & 0.051 (3; 0.0028; 30) & 0.042 (2; 0.0034; 58) & 0.042 (2; 0.0049; 96) & 0.042 (2; 0.0058; 137) \\
PRAD/ERG, CONCH v1.5, poly moment & 0.000 (1; 0.0019; 9) & 0.017 (1; 0.0031; 17) & 0.017 (1; 0.0044; 25) & 0.017 (1; 0.0057; 43) & 0.017 (1; 0.0064; 67) & 0.017 (1; 0.0064; 100) \\
CRC/MSI, H-optimus-1, pca mean & 0.105 (7; 0.0007; 7) & 0.109 (9; 0.0017; 15) & 0.105 (7; 0.0022; 26) & 0.105 (7; 0.0031; 50) & 0.100 (6; 0.0039; 90) & 0.095 (5; 0.0043; 138) \\
PRAD/ERG, H-optimus-1, pca moment & 0.000 (1; 0.0008; 19) & 0.070 (2; 0.0020; 44) & 0.070 (2; 0.0025; 69) & 0.070 (2; 0.0041; 124) & 0.058 (1; 0.0054; 198) & 0.058 (1; 0.0058; 278) \\
\bottomrule
\end{tabular}
}
\end{table}
\begin{table}[htbp]
\centering
\caption{Working-prior sweep for the same configurations: estimate ($k^*$; permutation null mean over 100 permutations) at each $v_\beta$; below, the range of the estimate ($k^*$) over five horseshoe chain seeds at $v_\beta = 1$ and the estimate ($k^*$) under the basic-binomial model-size prior. Nats.}
\label{tab:vbeta}
\scriptsize
\setlength{\tabcolsep}{2pt}
\resizebox{\textwidth}{!}{\begin{tabular}{lccccccc}
\toprule
Configuration & $v_\beta = 0.1$ & $0.3$ & $1$ & $3$ & $10$ & $30$ & $100$ \\
\midrule
CRC/MSI, Virchow2, pca mean & 0.040 (50; 0.0034) & 0.107 (11; 0.0037) & 0.118 (11; 0.0032) & 0.116 (11; 0.0024) & 0.106 (11; 0.0015) & 0.093 (11; 0.0009) & 0.063 (6; 0.0005) \\
PRAD/ERG, H-optimus-1, cosine moment & 0.077 (2; 0.0063) & 0.084 (2; 0.0057) & 0.084 (2; 0.0045) & 0.082 (2; 0.0034) & 0.078 (2; 0.0024) & 0.074 (2; 0.0016) & 0.069 (2; 0.0010) \\
PRAD/ETS, H-optimus-1, cosine moment & 0.133 (6; 0.0064) & 0.149 (6; 0.0058) & 0.150 (6; 0.0044) & 0.143 (6; 0.0031) & 0.118 (4; 0.0020) & 0.110 (4; 0.0013) & 0.084 (2; 0.0009) \\
\addlinespace[2pt]
CRC/MSI, CONCH v1.5, poly moment & 0.043 (50; 0.0030) & 0.046 (50; 0.0032) & 0.032 (50; 0.0026) & 0.088 (13; 0.0019) & 0.050 (5; 0.0011) & 0.038 (4; 0.0006) & 0.032 (4; 0.0003) \\
PRAD/ERG, Virchow2, cosine moment & 0.019 (50; 0.0055) & 0.044 (2; 0.0047) & 0.042 (2; 0.0034) & 0.039 (2; 0.0023) & 0.035 (2; 0.0013) & 0.031 (2; 0.0007) & 0.016 (1; 0.0003) \\
PRAD/ERG, CONCH v1.5, poly moment & 0.018 (1; 0.0076) & 0.018 (1; 0.0074) & 0.017 (1; 0.0057) & 0.015 (1; 0.0042) & 0.013 (1; 0.0028) & 0.011 (1; 0.0017) & 0.009 (1; 0.0009) \\
CRC/MSI, H-optimus-1, pca mean & 0.065 (4; 0.0034) & 0.097 (7; 0.0037) & 0.105 (7; 0.0031) & 0.103 (7; 0.0023) & 0.092 (6; 0.0015) & 0.085 (6; 0.0009) & 0.073 (5; 0.0005) \\
PRAD/ERG, H-optimus-1, pca moment & 0.066 (2; 0.0061) & 0.071 (2; 0.0054) & 0.070 (2; 0.0041) & 0.057 (1; 0.0028) & 0.055 (1; 0.0017) & 0.053 (1; 0.0010) & 0.051 (1; 0.0006) \\
\midrule
\multicolumn{8}{l}{Chain seeds (range over five seeds, $v_\beta = 1$) and basic-binomial size prior:} \\
CRC/MSI, Virchow2, pca mean & 0.118 to 0.118 (11 to 11) & 0.087 (6) & & & & \\
PRAD/ERG, H-optimus-1, cosine moment & 0.084 to 0.084 (2 to 2) & 0.084 (2) & & & & \\
PRAD/ETS, H-optimus-1, cosine moment & 0.150 to 0.150 (6 to 6) & 0.130 (4) & & & & \\
CRC/MSI, CONCH v1.5, poly moment & 0.032 to 0.104 (15 to 50) & 0.050 (4) & & & & \\
PRAD/ERG, Virchow2, cosine moment & 0.042 to 0.042 (2 to 2) & 0.042 (2) & & & & \\
PRAD/ERG, CONCH v1.5, poly moment & 0.017 to 0.017 (1 to 1) & 0.017 (1) & & & & \\
CRC/MSI, H-optimus-1, pca mean & 0.105 to 0.110 (7 to 8) & 0.083 (4) & & & & \\
PRAD/ERG, H-optimus-1, pca moment & 0.070 to 0.070 (2 to 2) & 0.058 (1) & & & & \\
\bottomrule
\end{tabular}
}
\end{table}
\begin{table}[htbp]
\centering
\caption{Patient-level sampling uncertainty of the twelve recorded arms. Half-sampling (recorded): mean of the estimate over 200 random halves of the patients, standard error at $n$ (delete-$d$ jackknife, which for half-samples is the s.d. of the half-sample estimates), 90 percent interval and median $k^*$ of the half-sample fits. Bootstrap with replacement, shown for the reason it is not used: mean and s.e. over 200 resamples and the 95th percentile of $k^*$, which reaches the full 50 because duplicated patients double-count evidence in the marginal likelihood. Nats.}
\label{tab:subsampling}
\scriptsize
\setlength{\tabcolsep}{2.5pt}
\resizebox{\textwidth}{!}{\begin{tabular}{llcccccccccc}
\toprule
 & & & & \multicolumn{4}{c}{Half-sampling (recorded)} & \multicolumn{3}{c}{Bootstrap with replacement} \\
\cmidrule(lr){5-8}\cmidrule(lr){9-11}
State & Model & $\widehat I$ & $k^*$ & Mean & s.e. & 90\% interval & $k^*$ median & Mean & s.e. & $k^*$ 95th pct. \\
\midrule
CRC/MSI & UNI v2 & 0.102 & 11 & 0.056 & 0.0344 & 0.045 to 0.158 & 3 & 0.116 & 0.0365 & 50 \\
 & Virchow2 & 0.118 & 11 & 0.067 & 0.0346 & 0.061 to 0.175 & 3 & 0.121 & 0.0381 & 50 \\
 & H-optimus-1 & 0.118 & 10 & 0.071 & 0.0302 & 0.068 to 0.167 & 3 & 0.135 & 0.0325 & 50 \\
 & CONCH v1.5 & 0.094 & 13 & 0.043 & 0.0275 & 0.049 to 0.140 & 1 & 0.094 & 0.0351 & 50 \\
PRAD/ERG & UNI v2 & 0.068 & 3 & 0.050 & 0.0327 & 0.015 to 0.122 & 1 & 0.125 & 0.0393 & 50 \\
 & Virchow2 & 0.042 & 2 & 0.032 & 0.0241 & 0.002 to 0.082 & 1 & 0.106 & 0.0406 & 50 \\
 & H-optimus-1 & 0.084 & 2 & 0.080 & 0.0357 & 0.025 to 0.143 & 2 & 0.159 & 0.0448 & 50 \\
 & CONCH v1.5 & 0.027 & 1 & 0.026 & 0.0176 & 0.000 to 0.056 & 1 & 0.076 & 0.0384 & 13.05 \\
PRAD/ETS & UNI v2 & 0.089 & 3 & 0.072 & 0.0344 & 0.032 to 0.145 & 2 & 0.133 & 0.0432 & 50 \\
 & Virchow2 & 0.091 & 5 & 0.053 & 0.0386 & 0.027 to 0.154 & 1 & 0.133 & 0.0478 & 50 \\
 & H-optimus-1 & 0.150 & 6 & 0.112 & 0.0421 & 0.081 to 0.219 & 2 & 0.185 & 0.0440 & 50 \\
 & CONCH v1.5 & 0.083 & 4 & 0.053 & 0.0323 & 0.029 to 0.136 & 1 & 0.126 & 0.0391 & 50 \\
\bottomrule
\end{tabular}
}
\end{table}
\begin{table}[htbp]
\centering
\caption{Tissue-sampling burden by state and model under the linear readout (mean pooling, linear PCA): tile size at 20X, whole-slide plug-in estimate $I_{\mathrm{full}}$, the fraction retained at 5 and 25 tiles, $N_{90}$ and $N_{95}$ in tiles with 90 percent intervals over 2,000 resamples of the 20 tile draws, and the corresponding tissue areas at about 0.5 microns per pixel. Nats.}
\label{tab:burden}
\scriptsize
\setlength{\tabcolsep}{3pt}
\resizebox{\textwidth}{!}{\begin{tabular}{llcccccccc}
\toprule
State & Model & Tile (px) & $I_{\mathrm{full}}$ & $I_5/I_{\mathrm{full}}$ & $I_{25}/I_{\mathrm{full}}$ & $N_{90}$ & $N_{95}$ & $A_{90}$ (mm$^2$) & $A_{95}$ (mm$^2$) \\
\midrule
CRC/MSI & UNI v2 & 256 & 0.129 & 0.72 & 0.94 & 15 [15, 15] & 30 [15, 40] & 0.25 & 0.49 \\
 & Virchow2 & 224 & 0.176 & 0.50 & 0.90 & 30 [20, 30] & 75 [40, 75] & 0.38 & 0.94 \\
 & H-optimus-1 & 224 & 0.143 & 0.81 & 0.95 & 15 [10, 15] & 20 [15, 30] & 0.19 & 0.25 \\
 & CONCH v1.5 & 512 & 0.070 & 0.37 & 0.86 & 30 [30, 40] & 75 [75, 100] & 1.97 & 4.92 \\
PRAD/ERG & UNI v2 & 256 & 0.026 & 0.88 & 0.98 & 15 [5, 20] & 25 [5, 25] & 0.25 & 0.41 \\
 & Virchow2 & 224 & 0.020 & 0.32 & 0.83 & 50 [20, 50] & 50 [30, 100] & 0.63 & 0.63 \\
 & H-optimus-1 & 224 & 0.048 & 0.30 & 0.90 & 20 [20, 40] & 75 [20, 100] & 0.25 & 0.94 \\
 & CONCH v1.5 & 512 & 0.022 & 0.38 & 0.94 & 25 [20, 40] & 75 [20, 75] & 1.64 & 4.92 \\
PRAD/ETS & UNI v2 & 256 & 0.061 & 0.66 & 0.93 & 20 [15, 25] & 50 [20, 75] & 0.33 & 0.82 \\
 & Virchow2 & 224 & 0.078 & 0.21 & 0.82 & 40 [40, 75] & 75 [75, 100] & 0.50 & 0.94 \\
 & H-optimus-1 & 224 & 0.064 & 0.35 & 0.89 & 40 [20, 40] & 40 [40, 75] & 0.50 & 0.50 \\
 & CONCH v1.5 & 512 & 0.046 & 0.24 & 0.93 & 25 [20, 50] & 75 [20, 100] & 1.64 & 4.92 \\
\bottomrule
\end{tabular}
}
\end{table}
\FloatBarrier
\subsection*{Tissue-sampling burden}
\label{app:burden}

\begin{figure}[htbp]
    \centering
    \includegraphics[width=\textwidth]{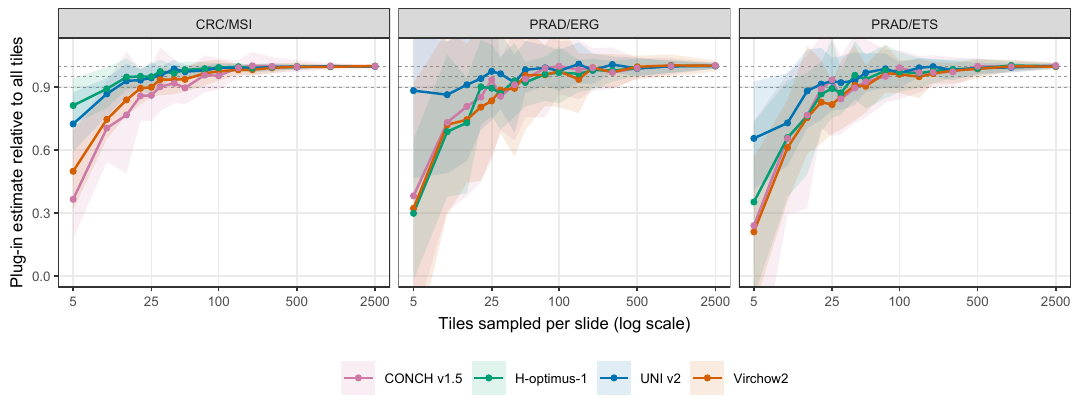}
    \caption{Tissue-sampling burden of the fixed mean-pooling, linear-PCA readout of each foundation model, by state. The plug-in estimate recomputed from $m$ tiles drawn at random per slide, relative to its value with all tiles, for $m$ on a 16-point grid from 5 to 2500 (log scale); line, mean over 20 draws; band, 5 to 95 percent range over draws; dashed lines, 90, 95 and 100 percent. Tile size differs between models (224, 256 and 512 pixels at 20X), so equal $m$ is not equal tissue area; the areas are given in Supplementary Table~\ref{tab:burden}.}
    \label{fig:burden}
\end{figure}

Supplementary Fig.~\ref{fig:burden} gives the curves behind the sampling-burden statement of the main text: for every model and state, the in-sample plug-in log-score gain of the model's fixed linear readout recomputed from $m$ tiles per slide, relative to its whole-slide value, from which $N_{90}$ and $N_{95}$ are read (Methods).

\FloatBarrier
\subsection*{Additional simulation results}
\label{app:sim_additional}

\begin{figure}[htbp]
    \centering
    \includegraphics[width=\textwidth]{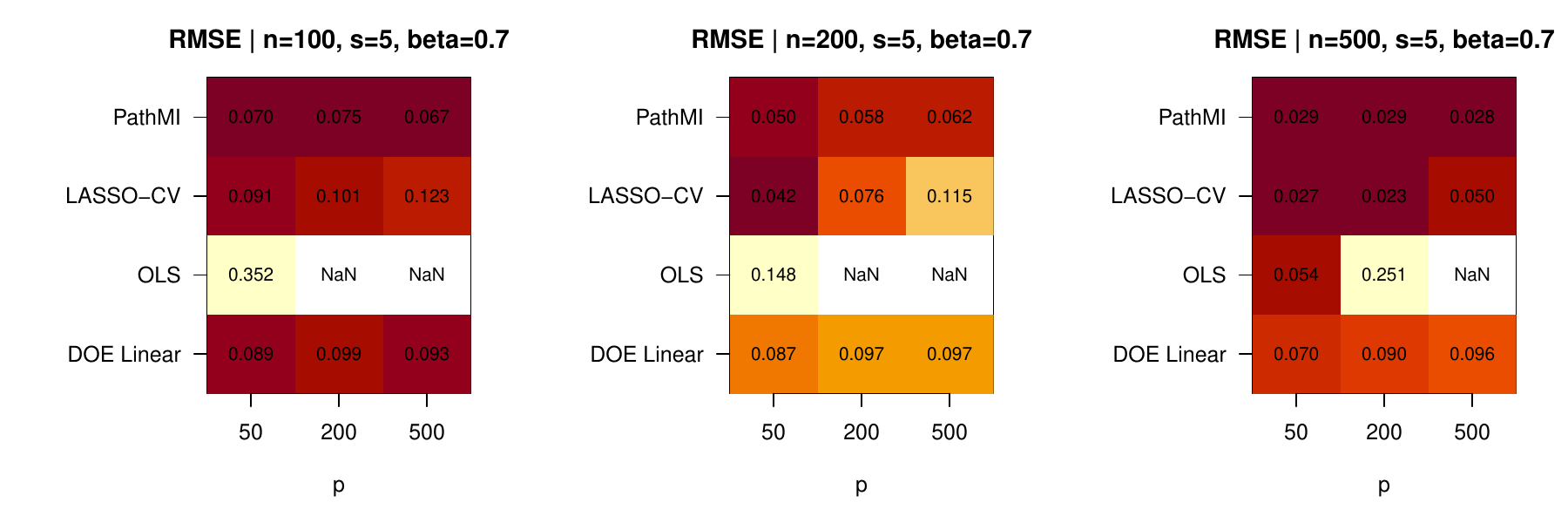}
    \caption{RMSE of the four estimators across the $(n, p)$ grid at $s = 5$ and $\beta = 0.7$; one panel per sample size, rows estimators, columns dimensionalities, each cell annotated with its RMSE. NaN marks undefined OLS estimates at $p \geq n$. Colour is rescaled within each panel.}
    \label{fig:rmse_heatmap}
\end{figure}

\begin{figure}[htbp]
    \centering
    \includegraphics[width=\textwidth]{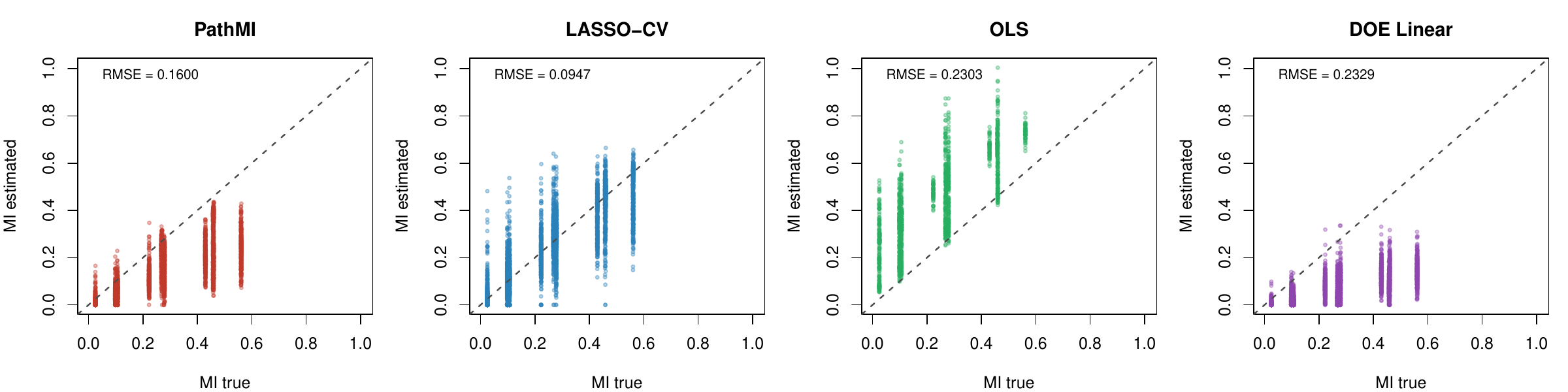}
    \caption{Estimated against true mutual information pooled over all replicates and cells, one panel per estimator, with the identity dashed and the pooled RMSE annotated. True information takes 24 distinct values, so every panel shows vertical bands; OLS shows fewer because it is undefined at $p \geq n$.}
    \label{fig:mi_scatter}
\end{figure}

\begin{figure}[htbp]
    \centering
    \includegraphics[width=\textwidth]{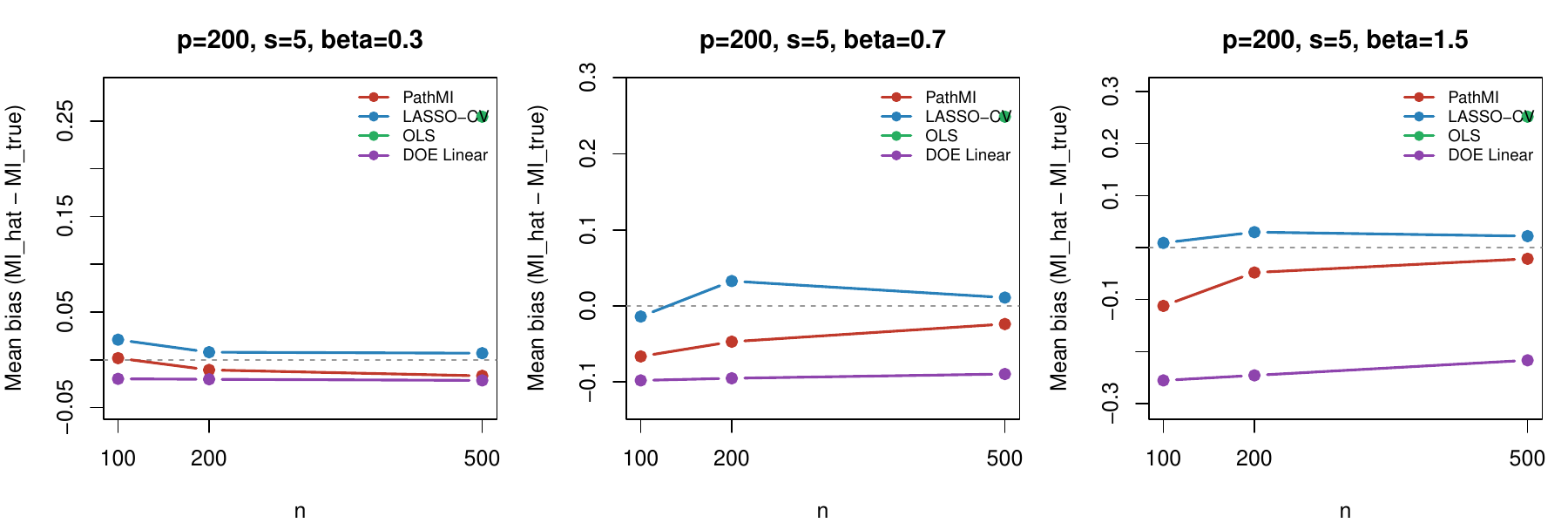}
    \caption{Mean bias against sample size $n$ at $p = 200$, $s = 5$, one panel per signal strength. OLS is undefined for $n \leq 200$; at $n = 500$ its bias is $+0.25$ nats at every $\beta$.}
    \label{fig:bias_by_n}
\end{figure}

\begin{figure}[htbp]
    \centering
    \includegraphics[width=\textwidth]{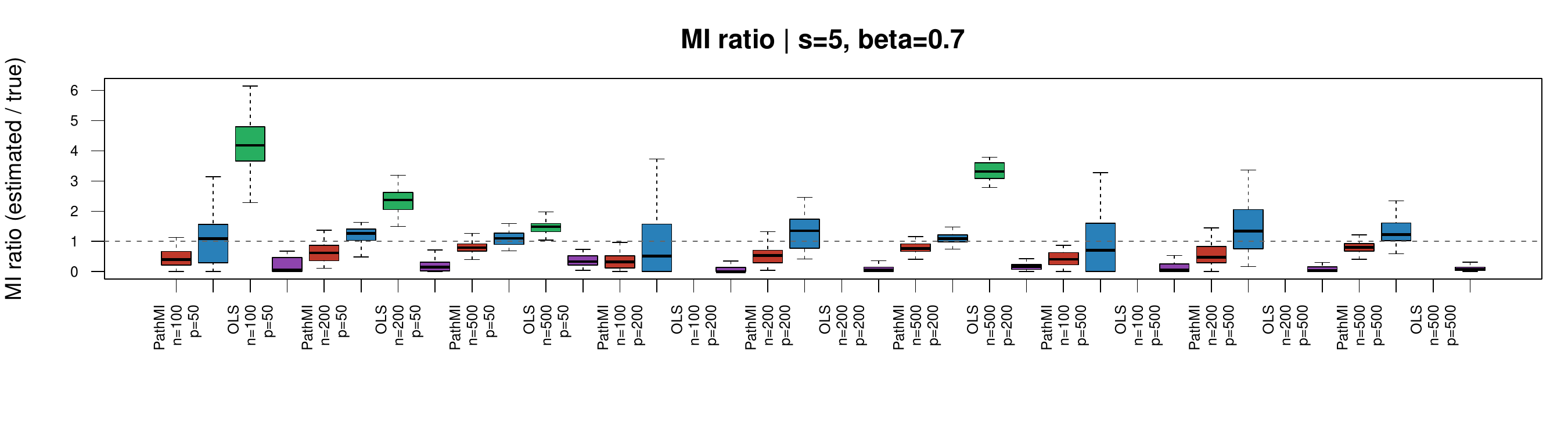}
    \caption{Distribution of the ratio of estimated to true information over 50 replicates for each estimator and $(n, p)$ cell at $s = 5$, $\beta = 0.7$; dashed line, ratio one; outliers suppressed; OLS absent where $p \geq n$.}
    \label{fig:ratio_boxplot}
\end{figure}

\begin{figure}[htbp]
    \centering
    \includegraphics[width=0.6\textwidth]{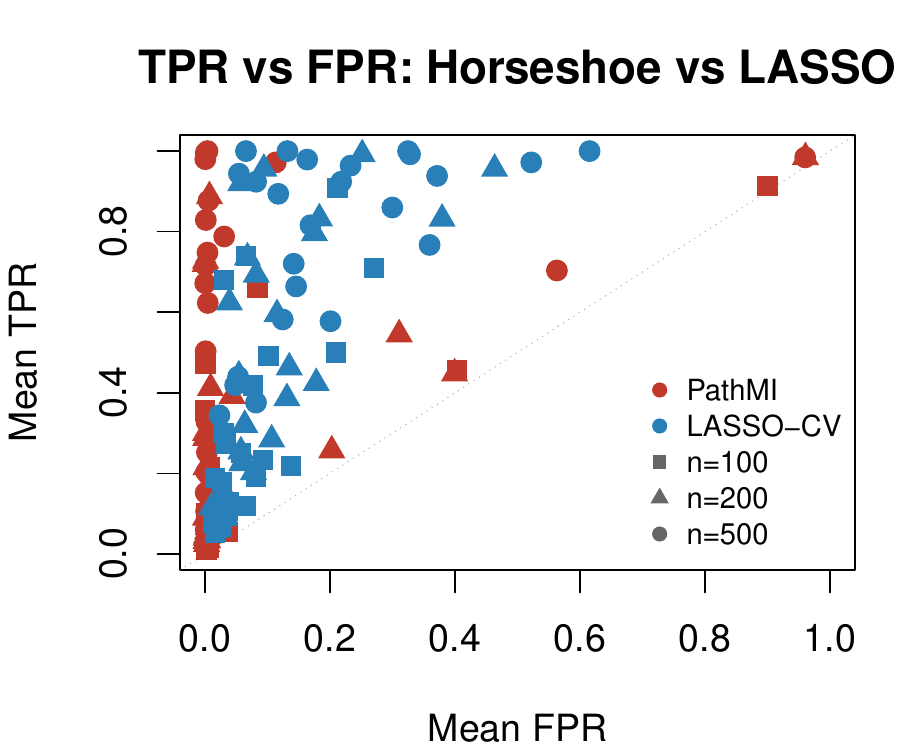}
    \caption{Mean true positive rate against mean false positive rate of selection for PathMI and LASSO-CV over all 72 cells; shape, sample size; dotted diagonal, no discrimination.}
    \label{fig:tpr_fpr}
\end{figure}

\begin{figure}[htbp]
    \centering
    \includegraphics[width=\textwidth]{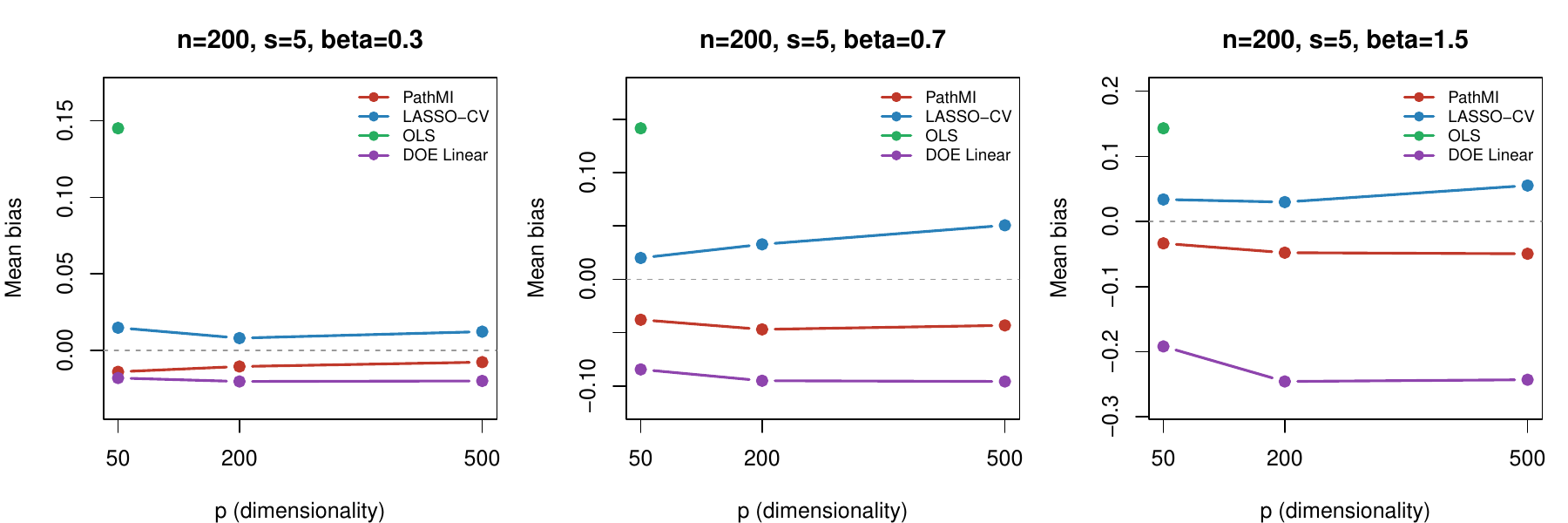}
    \caption{Mean bias against dimensionality $p$ at $n = 200$, $s = 5$, one panel per signal strength; OLS appears only at $p = 50$.}
    \label{fig:bias_vs_p}
\end{figure}

\begin{figure}[htbp]
    \centering
    \includegraphics[width=\textwidth]{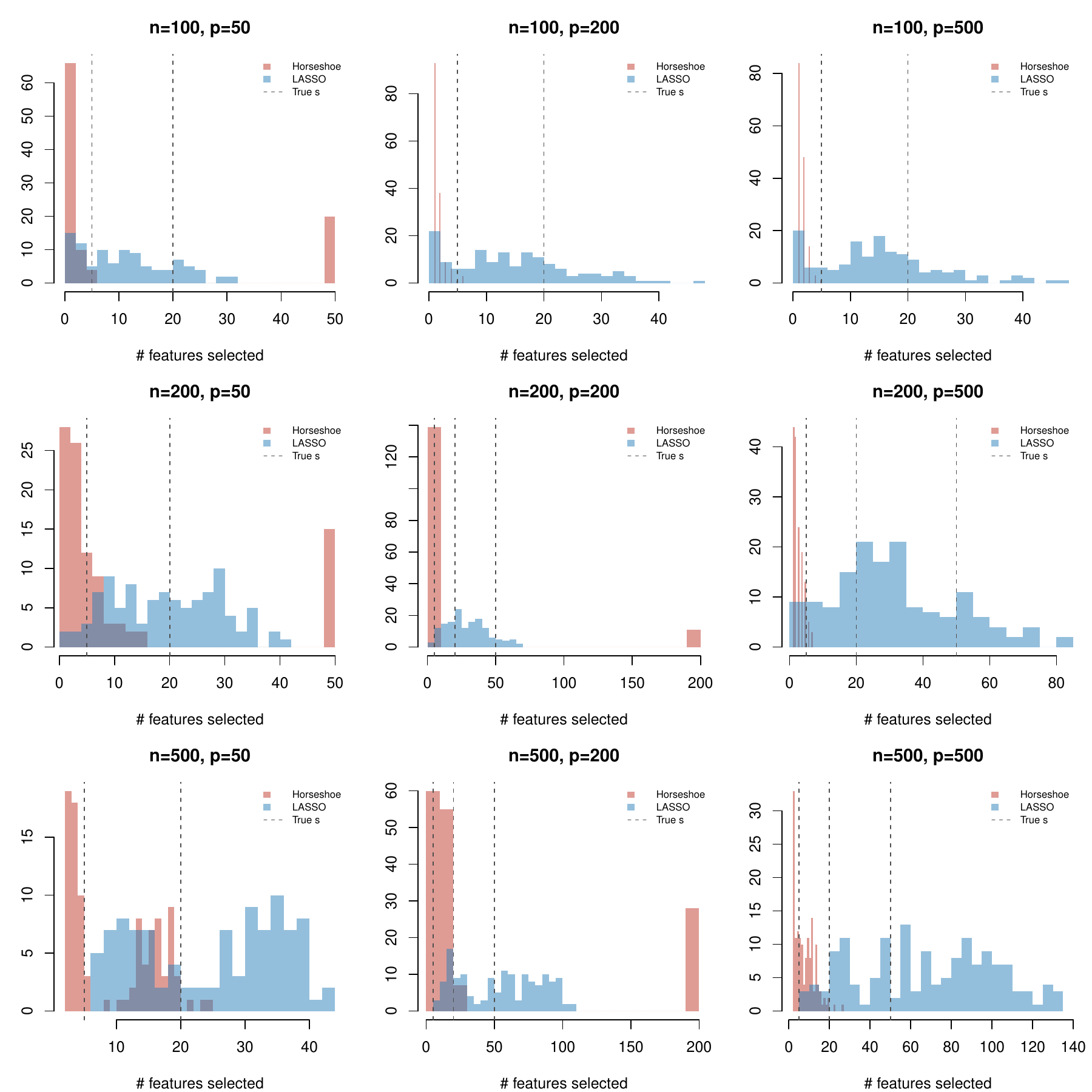}
    \caption{Number of features selected by PathMI (red) and LASSO-CV (blue) over 50 replicates per cell at $\beta = 0.7$, pooled over $s$; dashed lines, the true $s$ values in each panel.}
    \label{fig:nselected}
\end{figure}

The ratio distributions (Supplementary Fig.~\ref{fig:ratio_boxplot}) decompose the error into bias and variance. PathMI ratios are centred below one in every cell and tighten with $n$: the median rises from $0.32$ (interquartile range $0.13$ to $0.53$) at $n = 100$, $p = 200$ to $0.80$ ($0.68$ to $0.93$) at $n = 500$, $p = 500$. LASSO-CV ratios are centred nearer one but with wide upper tails in high dimension ($1.34$, range $0.77$ to $2.03$, at $n = 200$, $p = 500$), the signature of occasional large over-selection; OLS ratios are inflated wherever $p$ approaches $n$ (median $4.18$ at $n = 100$, $p = 50$); DOE Linear ratios stay below $0.35$ in every cell. Selection accuracy (Supplementary Fig.~\ref{fig:tpr_fpr}) shows the mechanism: over all cells LASSO-CV attains a true positive rate of $0.536$ at a false positive rate of $0.132$, PathMI $0.329$ at $0.072$, and at $n = 500$, $p = 500$ the false positive rates are $0.096$ against $0.001$. For estimating information rather than identifying features, the false positive rate is the consequential one, since every noise feature admitted inflates the likelihood ratio. Bias against $p$ (Supplementary Fig.~\ref{fig:bias_vs_p}) is monotone increasing for LASSO-CV ($+0.020$, $+0.033$, $+0.051$ nats at $\beta = 0.7$ for $p = 50$, $200$, $500$), flat for PathMI ($-0.038$, $-0.047$, $-0.043$) and flat at a level set by signal strength for DOE Linear. The selected counts (Supplementary Fig.~\ref{fig:nselected}) complete the picture: at $n = 200$, $p = 200$, $\beta = 0.7$, PathMI selects a median of 1, 3 and 4.5 features for $s = 5$, $20$ and $50$ where LASSO-CV selects 13, 33.5 and 39, and at $n = 500$, $p = 500$ LASSO-CV's median selection grows to 70 features against 7 for PathMI, because larger samples give the cross-validated fit more power to admit noise features correlated with the true signals.

\end{document}